\documentclass{optica-article}

\journal{opticajournal} 

\articletype{Research Article}

\newif\ifjournalversion
\journalversionfalse  

\ifjournalversion
  \usepackage{lineno}
  \linenumbers
\fi

\usepackage{bm}

\begin{document}

    \title{Unrolling the shutter in 3D: Efficient 4D measurements of moving objects with stereo event cameras and structured illumination}

    \author{%
        Christoph Freitag,\authormark{1,2,*}
        Aliya Turelli Khusainova,\authormark{1}
        Stefan Heist,\authormark{1}
        Andreas Stark,\authormark{3}
        Peter Kühmstedt,\authormark{1}
        Gunther Notni,\authormark{1,4} and
        Christian Franke\authormark{3,5,6}%
    }
    
    \address{%
        \authormark{1}Fraunhofer Institute for Applied Optics and Precision Engineering IOF, Albert-Einstein-Str. 7, 07745 Jena, Germany\\
        \authormark{2}Friedrich Schiller University Jena, Institute of Applied Physics, Albert-Einstein-Str. 15, 07745 Jena, Germany\\
        \authormark{3}Friedrich Schiller University Jena, Institute of Applied Optics and Biophysics, Max-Wien-Platz 1, 07743 Jena, Germany\\
        \authormark{4}Ilmenau University of Technology, Group for Quality Assurance and Industrial Image Processing, Gustav-Kirchhoff-Platz 2, 98693 Ilmenau, Germany\\
        \authormark{5}Friedrich Schiller University Jena, Jena Center for Soft Matter, Philosophenweg 7, 07743 Jena, Germany\\
        \authormark{6}Friedrich Schiller University Jena, Abbe Center of Photonics, Albert-Einstein-Str. 6, 07745 Jena, Germany
    }
    
    \email{\authormark{*}christoph.freitag@iof.fraunhofer.de}

    \begin{abstract*}

        Measuring the 3D shape of an object that moves significantly during a single structured-light scan is challenging. Resulting mixed measured signals are hard to disentangle, which can be resolved by measuring fast. We present a stereo system for reduced measurement speed in which two event cameras observe a projected contrast edge sweeping across the scene. The system reconstructs valid 4D (3D+time) points with subscan-resolved timestamps even under strong subscan object motion.
        A rolling-shutter-like effect on these points is compensated using an estimated object trajectory, tested with constant linear motion. Over part of the tested range, reducing the scanning frequency improved agreement with a static reference for the event-based system, while agreement generally deteriorated for a comparative frame-based system.
    
    \end{abstract*}

    \section{Introduction}

        Active stereo photogrammetry is used for highly precise measurements of object surface geometry from sub-millimeter down to few-micrometer uncertainties.
        In inspection tasks, such as measuring the geometric deviations of machined parts, there are two extremes in a spectrum of methods for measuring their surfaces.
        On one side of the spectrum, objects need to rest, potentially interrupting production workflow.
        On the other side, they are measured in motion, which typically requires technologically challenging high-speed projections coupled with high-speed cameras and / or complex motion compensation models.
        We investigated the long-standing question whether objects in fast motion can be scanned slowly, but still reconstructed accurately and used event cameras instead of frame cameras for that purpose.

        In active (stereo) photogrammetry, an object's surface is sampled remotely by structured light projections while measuring back-scattered or re-emitted light~\cite{Luhmann2020,Marrugo2020}.
        Most of these methods make use of the concept of scans, i.e., within a certain temporal window they sample the (common) field of view either sequentially~\cite{Landmann2021} or in parallel, such as in time-of-flight cameras~\cite{He2019} and fringe projection setups~\cite{Marrugo2020}.
        Many of these methods assume that during the temporal interval of a single scan, no significant object motion is allowed for temporal consistency of measurements~\cite{Heist2018}.
        That way, mixed signals in a camera pixel from different projected coding sequences are avoided~\cite{Lu2021motionReview}.
        Consequently, in order to measure the shapes of moving objects, scans have to be sufficiently fast to reach a quasi-static situation during their corresponding short temporal windows~\cite{Heist2018}. This requires high-speed measurements for even small object speeds.
        Other approaches allow for significant subscan motion by combining motion modeling, estimation, and compensation with the reconstruction process~\cite{Lu2021motionReview}.
        These approaches are complex and limited in generality with regards to allowed forms of motion.
        Difficulties of both worlds can be overcome efficiently with a sparsely and sequentially scanning light source and event cameras.
        While this combination of light source with event cameras has been reported in literature before, its advantage for allowing significant subscan motion and therefore slower scanning rates has not yet been discussed before to the best of the authors' knowledge.

\begin{figure}[h]
            \centering
            \includegraphics{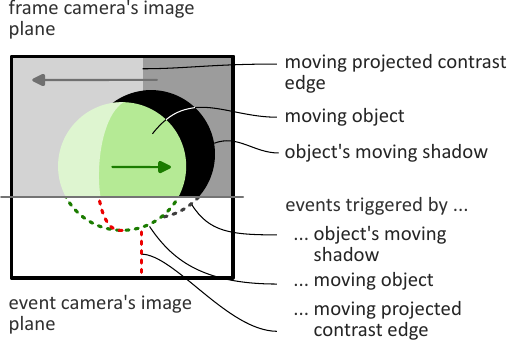}
            \caption{
                Comparison of the frame and event modality.
                A camera observes a moving sphere (green) being sampled by a contrast edge.
                A frame camera measures what is shown in the upper part, i.e. back-scattered light from sphere and background plane as well as intensity differences on both sides of the the projected contrast edge.
                An event camera registers signals only from pixels whose brightness changes, depicted in the lower part.
                The projected contrast edge, the moving sphere's boundary, and the sphere's shadow's boundary stimulate pixels.
            }
            \label{fig:contrast-edge-ambiguity}
        \end{figure}

        In contrast to frame cameras, event cameras~\cite{Gallego2022,Chakravarthi2025,Finateu2020,Suh2020,Taverni2018} adapt their measurements to the dynamics of the observed scene.
        Instead of externally triggering pixels to perform radiometric measurements at a given frame rate, they let each pixel independently monitor the incoming radiometric flux.
        Only when a pixel's brightness deviates from the previously memorized level more than configurable thresholds, it independently triggers a measurement.
        Such measurements contain the pixel's row and column $(r,c)$, some radiometric information, such as the polarity, indicating whether brightness increased or decreased, and the timestamp $t$.
        Events are only generated where and when sufficient changes in brightness occur (see Fig.~\ref{fig:contrast-edge-ambiguity}).

        \begin{figure}
            \centering
            \includegraphics[width=\linewidth, page=3]{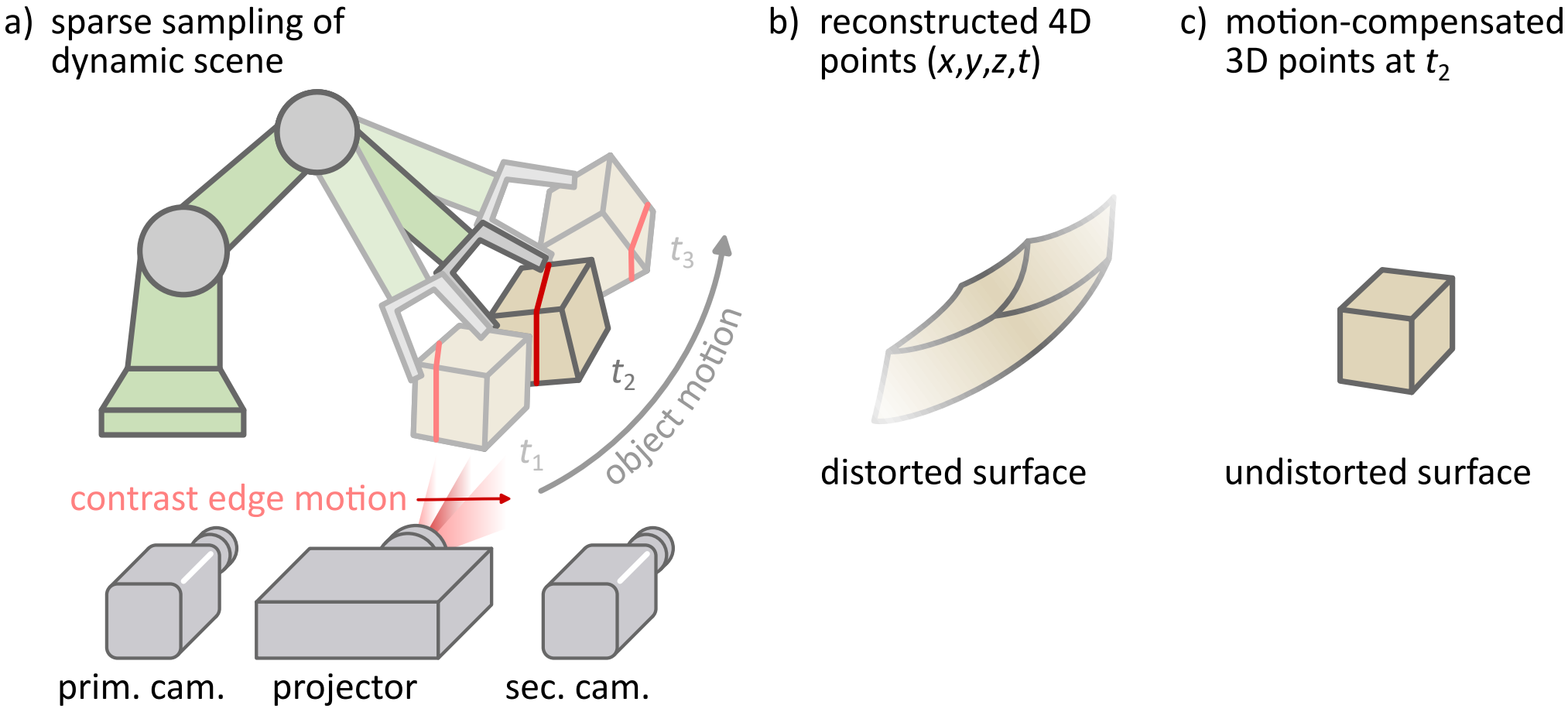}
            \caption{\textbf{a)}: A dynamic scene is probed with a projector that swipes a contrast edge over the object as it moves. \textbf{b)}: Sparse sampling of the object's surface with significant subscan motion leads to rolling-shutter-like distortions in 4D space. \textbf{c)}: The original shape is recovered by knowing each point's subscan-resolved time and inverting its trajectory to a common time.}
            \label{figure-rolling-shutter-like-effect-and-compensation}
        \end{figure}

        Active photogrammetry with event cameras has been shown to work with static and dynamic scenes (see Sec. \ref{sec:related-works}).
        However, there are multiple opportunities and open questions which, to the best of our knowledge, we address for the first time.
        First, current literature has not touched on event-camera-based active photogrammetry that allows for significant subscan-motion.
        We show that a combination of sequential scanning and motion compensation enable event cameras to reach into high-object-speed and low-scanning-frequency regimes as has been attempted with frame cameras for many years.
        Second, we argue that with significant subscan motion, reconstructed 4D points show a temporally resolved rolling-shutter-like effect (see Fig. \ref{figure-rolling-shutter-like-effect-and-compensation}).
        The high subscan temporal resolution allows to invert this rolling-shutter-like effect by applying motion modeling, estimation and compensation directly on already valid 4D (3D+time) points.
        Third, 4D measurements with event-camera-based active photogrammetry have only been evaluated in accuracy for static scenes and only shown qualitatively for dynamic scenes.
        In this work, we evaluate accuracy and other measures of event-camera-based dynamic measurements.
        Fourth, no direct comparison between an active event-based and active frame-based stereo 4D sensor has been reported.
        We present such comparative measurements for dynamic scenes with a frame-based approach.
        Thus, we fill multiple gaps in literature and extend the boundary of measurement problems solved by event-based active stereo photogrammetry.

        Our results showcase that our event-camera-based 4D sensor behaves differently compared to a closely configured frame-camera-based 4D sensor when moving towards lower scanning frequencies and higher object speeds.
        Specifically, the frame-based measurements' deviations from the ground truth rise sharply towards lower scanning frequencies, indicating broken spatio-temporal consistency.
        In contrast, the event-based accuracy improves towards slower scanning frequencies and support the concept of high subscan temporal resolution of the system.
        Thus, high costs for high-speed cameras or from inspection-induced stops in production workflows may be avoided with an event-camera-based 4D sensor.
    
    \section{Related Works}
    \label{sec:related-works}

        \begin{figure}
            \centering
            \includegraphics[page=2, width=0.9\linewidth]{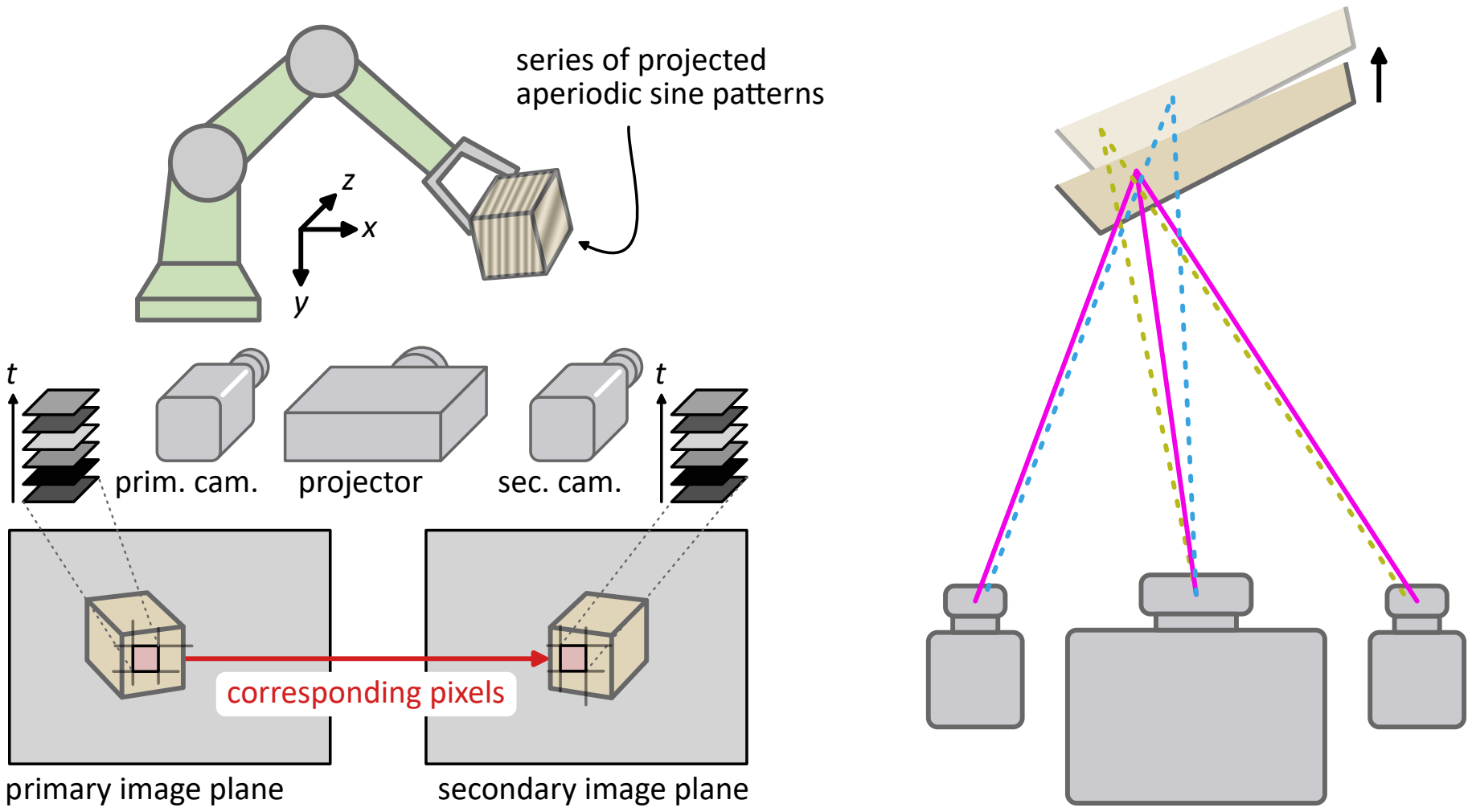}
            \caption{\textbf{Left}: One possible implementation of active stereo photogrammetry. A structured light source projects a series of patterns, whereby each surface element of a static scene receives a temporal intensity fingerprint. Camera pixels observing the same surface element see similar intensity fingerprints. \textbf{Right}: When the surface element moves along depth, signals from pattern regions are mixed in camera pixel measurements originally observing the same surface element. Because perspective dictates which signals are mixed, the pixels originally seeing the same signal diverge in their measurements of the same scan, distorting or breaking the correspondence search.}
            \label{figure-related-works-mixed-signals}
        \end{figure}

        Frame-based for subscan-resolving active stereo photogrammetry show strengths in various special cases and limitations beyond their scope.
        We specifically visit active frame-based methods (see Fig. \ref{figure-related-works-mixed-signals}) as they are most relevant in comparison with this paper's event-based approach.
        We don't consider single-shot variants which are fast but sacrifice lateral resolution and high-frequency details~\cite{Albrecht1998}.
        Instead, we focus on active frame-based approaches that project a series of patterns into the scene while one camera or a pair of cameras observes reflected / re-emitted light.
        With significant subscan motion, temporal fingerprints on object surface elements become mixed as the surface element moves across multiple projector and camera rays associated with different pixels (see Fig. \ref{figure-related-works-mixed-signals}).
        There are various approaches to motion modeling, estimation, and compensation which address this signal mismatch.
        They all come with different limitations in scene geometry and allowed form of motion.
        Most have in common that motion is modeled implicitly as part of the reconstruction.
        Consequently, accurate 4D points don't emerge until after motion compensation.
        He et al.~\cite{He2025} show extreme subscan motion of $125\,\text{px/scan}$ with the limitation that motion is only allowed along the iso-phase direction, i.e.
        only along the fringes and not in depth, which amounts to motion along a single dimension.
        While Lu et al.~\cite{Lu2013trackingPSP} show arbitrary motions in a 2D plane, their approach is limited to rigid motions along two dimensions.
        As in the previous example, their approach is not made for arbitrary scene geometries due to their reliance on the small number of three fringe patterns resulting in phase ambiguity with discontinuous depth.
        Robustness to discontinuities beyond $2\pi$ would require more patterns, increasing a scan's duration and therefore motion during a scan.

        In contrast to such frame-based methods, our approach's 4D reconstruction works independently of any motion compensation even under strong subscan motion.
        As visualised in Fig.~\ref{figure-rolling-shutter-like-effect-and-compensation}, 4D reconstructed points are valid for the subscan-resolved time of their measurement, but skewed in time.
        Motion compensation is applied on valid 4D points after 4D reconstruction, which makes it a generic method.
        Furthermore, our approach explicitly allows for a depth motion component and is immune to depth discontinuities in the object's geometry.
        
        One special case are line scanners above a conveyor belt where each object moves for its entire length for a complete single scan.
        Typically, a 2D frame camera observes the laser line's deformation \cite{Marrugo2020} in a series of sparse measurements while the objects are moving at constant linear speed along the conveyor belt.
        Another approach projects a series of line patterns with much faster stereo 1D line cameras measuring intensities for correlation or phase retrieval \cite{Lilienbaum2015}.
        However, such systems rely on a constant linear motion and are not designed for arbitrary object trajectories.
        Yet, in principle they could measure surface parts with arbitrary motion as long as they pass under the laser line comparable to our presented approach with a resting contrast edge.
        In contrast, our approach repeatedly samples the entire common field of view of the event cameras, which also allows for motion patterns which would never pass a resting contrast edge.
        Given the stated limitations of frame-based subscan-motion-allowing methods, we leave the frame-based world and replace frame cameras by event cameras.

        3D reconstructions with event cameras are possible with a variety of methods which are summarized in a recent review~\cite{Cai2026survey}.
        Many of them work passively~\cite{Ghosh2025}, with either one~\cite{Kim2016,Rebecq2018,Gallego2018,Cho2021,Chamorro2022} or two~\cite{Eibensteiner2014,Schraml2015,Firouzi2016,Zhou2018,Zhu2018ECCV,Zhou2021} event cameras, and are thus independent of structured light sources and their limitations in the size of the measurement volume.
        However, they reconstruct sparse or semi-sparse point clouds.
        When aiming for fully measured dense point clouds of the surfaces of objects, as we do, such passive methods are not sufficient.
        We therefore further dive into the field of 4D measurements with event cameras and active illumination.

        There are multiple works that have shown how to use one event camera~\cite{Muglikar2021,Muglikar2021guided,Fu23,Huang21,Matsuda2015,Mangalore2020} or two event cameras~\cite{Martel2018} in tandem with an active source of illumination for shape measurement.
        We examine some of them to show what we extend or how we deviate in our approach. One key difference is our approach to structured illumination~\cite{Freitag25}, in which as much of the event cameras' fields of view as possible is flooded with light.
        Such strong illumination puts the pixels in a low-noise regime.
        A moving sharp transition between a brighter and a darker, section with controlled ratio produces a sparsely sampling contrast edge.
        In contrast, laser point or line approaches rely on ambient illumination to reduce noise which might not be sufficient to reach low-noise regimes~\cite{Finateu2020, Freitag25}.

        Muglikar et al.~\cite{Muglikar2021} and Fu et al.~\cite{Fu23} probe static and dynamic scenes with a laser point projector (with varied intensity in the second case) and observe reflected light with a temporally synchronized event camera.
        They build variants of time maps for each scan based on last events per pixel and/or time binning for matching events with the known projector's time map and triangulating 4D points.
        These approaches successfully reconstruct static and dynamic scenes.
        As far as we understand, there is no distinction between events stimulated by the projector and those stimulated by moving high-contrast features of objects.
        At the same time, these works assume quasi-stasis during single scans or do not address rolling-shutter-like distortions in the case of significant subscan motion.
        In both works, the authors didn't evaluate their dynamic 4D measurements for accuracy, which Muglikar et al. acknowledge explicitly.

        In a previous work, we also investigated event-to-frame conversion ~\cite{Freitag25}.
        Our frames were supplied to a classical stereo correlation algorithm, which produced depth maps for single scans of a measurement volume with static scenes.
        While this approach factors in that in an event camera's pixel, multiple events can be generated by a single passing of the contrast edge, it cannot handle the ambiguity from multiple simultaneous contrast edge stimuli during one scan.
        It also suffered from information loss from binning in the temporal domain.
        For a given reference pixel, it chooses the strongest correlation for a matching candidate among potentially multiple temporally matching (sub)pixels in the other camera, which might be a wrong match.

        Besides our previous approach~\cite{Freitag25} with a stereo setup of event cameras and active illumination, Martel et al.~\cite{Martel2018} also observe a scene with a pair of event cameras and sample it with a laser point.
        They present reconstructions of only static scenes and propose that in dynamic scenes, a blinking laser point can create more events than contrast-rich features of moving objects to distinguish between these two classes of signals.

        Dashpute et al.~\cite{Dashpute2026} use two crossed laser lines to probe the measurement volume across two directions. They wire deflectometry with reconstructed diffusely reflective surfaces as virtual screens into their photogrammetric pipeline to also recover a scene's specularly reflective surfaces.
        Their approach to event reconstruction clusters multiple events per contrast stimulus in the spatial domain for subpixel localization.
        In contrast, we introduce a clustering in the temporal domain.
        While they achieve high measurement speeds for dynamic diffuse surface scenes, they focus on evaluating accuracy for static scenes and imply results for dynamic scenes.
        They also assume quasi stasis and make measurements fast to avoid significant sub-scan motion or ignore the rolling-shutter-like distortion caused by significant subscan motion.

        We thus contribute for the first time an approach to event-based photogrammetry with subscan motion, a demonstration to handle the resulting rolling-shutter-like effect, quantitative evaluations of event-based dynamic measurements and a comparison with frame-based measurements.
    
    \section{Methodology}
    \label{sec:methodology}

        For 4D reconstruction of dynamic scenes with event cameras, we revisit almost all aspects of a typical 4D reconstruction pipeline:
        We detect distinct contrast edge stimuli made of temporally dense bursts of multiple events freely on the temporal axis without a limiting frame rate or binning.
        Contrast edge stimuli are matched temporally, but not in a classical one-to-one relation as in commonly used disparity maps, but a one-to-many relation with ambiguity.
        Matched contrast edge stimuli in both event cameras are triangulated with classical epipolar geometry.
        The ambiguity of the one-to-many relation of contrast edge stimuli is resolved in the reconstructed 4D point cloud based on a spatio-temporal model of the structured illumination.
        As a last post-processing stage, motion estimation and compensation is applied to 4D point clouds of dynamic scenes.
        We only investigate constant linear motions with a significant depth component as a proof of concept, but provide an outlook for possible generalizations.

        Applicants of this work's method would greatly benefit from real-time processing.
        Currently, computation is fully offline and not capable of real-time performance.
        However, we envision a 4D sensor that is capable of streaming 4D points with very low latency after their corresponding surface elements have been sampled by the contrast edge.
        This sensor might even be able to produce 4D points of parts of a scene while a scan has not yet finished.
        Optimizing the reconstruction pipeline for this scenario requires significant algorithmic advances compared to the current state and is a promising subject for future research.

        \subsection{Model of event-generating process}

\begin{figure}
                \centering
                \includegraphics{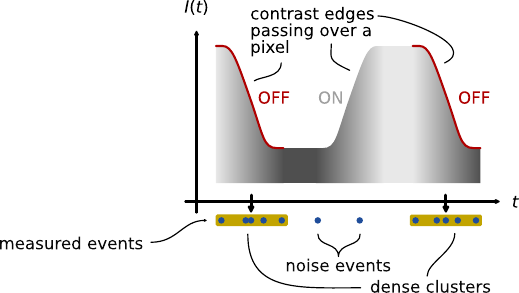} \hspace{3.2cm}
                \caption{
                    Visualization of a contrast edge passing over a single pixel of an event camera.
                    The pixel observes a drop (or increase) in intensity over time, but in this configuration ignores the increases.
                    Dense clusters (yellow sections) of events (blue circles) are produced (with some latency) by the pixel, mixed with noise events.
                }
                \label{fig:stimulus-principles}
            \end{figure}

            In order to understand how the contrast stimulus of a moving contrast edge is reflected in measured raw events (see Fig.~\ref{fig:stimulus-principles}), we derive a simple probabilistic model of temporal distances between successive events of a pixel.
            We make a few assumptions, which are generalized from literature and observations.
            We model two sources of events:
            First, radiometric changes in brightness, denoted as contrast stimuli, generate bursts of events when they hit an event camera's pixel.
            At this point, we make no distinction between a contrast stimulus induced by our structured illumination versus a one caused by a moving object's contrast feature.
            Second, electronic noise~\cite{Finateu2020,Hu2021v2e} triggers “false” events, which we call \emph{noise events}.
            Because pixels of event cameras vary much in their response to radiometric changes~\cite{Finateu2020}, our model is a per-pixel model instead of a model that would unify the responses of all pixels with the same parameters~\cite{Freitag25}.

            We classify events into hot noise, inter-stimulus events, and intra-stimulus and cold-noise~\cite{Finateu2020,Hu2021v2e} events by considering their distances $\Delta t$ to their preceding and succeeding event in the same pixel.
            The total probability $\rho_\mathrm{obsv}(\Delta t)$ to observe $\Delta t$ is a weighted superposition of the probability $\rho_\mathrm{hot}(\Delta t)$ that $\Delta t$ is the distance between two hot-noise events, the probability $\rho_\mathrm{stim}(\Delta t)$ that it is the distance between two events of the same radiometric stimulus, and the probability $\rho_\mathrm{sep}(\Delta t)$ that it separates the last and first event of two consecutive stimuli or cold noise:
            \begin{equation}
                \eta_\mathrm{obsv}\rho_\mathrm{obsv}(\Delta t) = \eta_\mathrm{hot}\rho_\mathrm{hot}(\Delta t) + \eta_\mathrm{stim}\rho_\mathrm{stim}(\Delta t) + \eta_\mathrm{sep}\rho_\mathrm{sep}(\Delta t)
            \end{equation}
            with
            \begin{equation}
                \int_0^\infty \mathrm d\Delta t \; \rho(\Delta t)=1 \quad \forall\,\rho \in \left\{\rho_\mathrm{obsv},\rho_\mathrm{hot},\rho_\mathrm{stim},\rho_\mathrm{sep}\right\}, \quad \eta_\mathrm{obsv} = \eta_\mathrm{hot} + \eta_\mathrm{stim} + \eta_\mathrm{sep}
            \end{equation}
            $\eta_\mathrm{obsv}$, $\eta_\mathrm{hot}$, $\eta_\mathrm{stim}$ and $\eta_\mathrm{sep}$ denote the probabilistic counts of respective $\Delta t$s.
            We assume that the probability distributions $\rho_\mathrm{hot}$, $\rho_\mathrm{stim}$, and $\rho_\mathrm{sep}$ are well separated through the two boundaries $0<\Delta t_\mathrm{hot}\ll \Delta t_\mathrm{sep}$ such that
            \begin{equation}
                \begin{split}
                    \int_0^{\Delta t_\mathrm{hot}} \mathrm d\Delta t\;\rho_\mathrm{hot}(\Delta t) > 1-\epsilon, \;\;
                    \int_{\Delta t_\mathrm{hot}}^{\Delta t_\mathrm{sep}} \mathrm d\Delta t\; \rho_\mathrm{stim}(\Delta t) > 1-\epsilon, \;\;
                    \int_{\Delta t_\mathrm{sep}}^\infty \mathrm d\Delta t \; \rho_\mathrm{sep}(\Delta t)> 1-\epsilon
                \end{split}
            \end{equation}
            with $0<\epsilon \ll 1$, i.e. most of each distribution's mass is located within the bounds of the integrals. Events are classified based on these boundaries and their temporal distances $\Delta t_-$ and $\Delta t_+$ to the preceding and succeding event in the same pixel:
            \begin{equation}
                \begin{cases}
                    \mathrm{hot}&\mathrm{if} \; \Delta t_-<\Delta t_\mathrm{hot} \lor \Delta t_+<\Delta t_\mathrm{hot}\\
                    \mathrm{sep}&\mathrm{if} \; \Delta t_->\Delta t_\mathrm{sep}\land \Delta t_+>\Delta t_\mathrm{sep}\\
                    \mathrm{stim}&\mathrm{else}
                \end{cases}
            \end{equation}

            Hot-pixel events are removed while $\Delta t\ge\Delta t_\mathrm{sep}$ identify gaps between dense event clusters from contrast stimuli.
            A reconstructed contrast stimulus is the median timestamp of such a dense event event cluster.
            $\Delta t_\mathrm{hot}$ is assumed to be very low with little variance, allowing for a static value~\cite{Freitag25}.
            Because separating times between marginal events of stimulus clusters and or cold noise events can vary depending on the measurement situation, we attempt to find these automatically by applying Otsu's method~\cite{Otsu79} to all temporal distances of successive events of a pixel to find an optimal separating distance $\Delta t_\mathrm{sep}$.
            $\Delta t_\mathrm{sep}$ is not assumed to be equal for all pixels and therefore computed for each pixel individually.
            Otsu's method in this case minimizes inter-stimulus variance and variance of distances between marginal events of stimulus clusters and/or cold noise events, while simultaneously maximizing the variance between the two classes.
            That way, stimulus reconstruction has only $\Delta t_\mathrm{hot}$ as one single global parameter.

        \subsection{Finding corresponding contrast stimuli in both event cameras}
        \label{sec:matching}

\begin{figure}
                \centering
                \includegraphics[width=\linewidth]{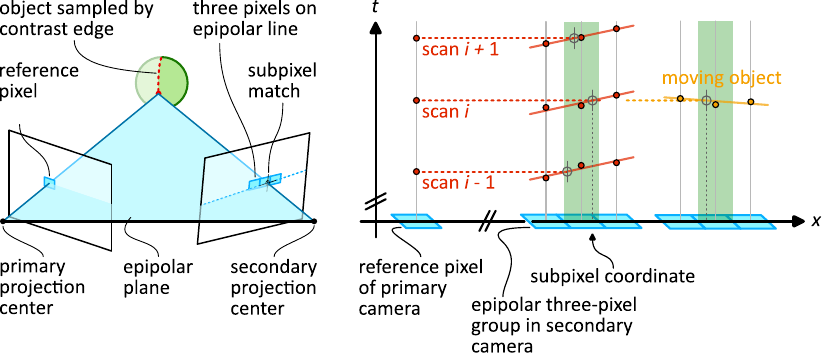}
                \caption{
                    \textbf{Left}:
                    Epipolar geometry serves as a geometrical constraint for reconstructed stimuli which might have originated at the same surface element.
                    \textbf{Right}:
                    Additional temporal and velocity (slope) constraints are applied to geometrically corresponding stimuli.
                    Ambiguity from simultaneous stimuli on the same epipolar line is retained at this stage, producing multiple matches.
                }
                \label{fig:temporal-matching}
            \end{figure}

            Corresponding reconstructed contrast stimuli are pairs of stimuli, one from each event camera, whose generating brightness change likely originated at the same surface element of a measured object.
            Fig.~\ref{fig:temporal-matching} shows the geometrical and temporal constraints that are applied to identify candidates of such pairs of stimuli.
            Two reconstructed stimuli are assumed to not have originated at the same surface element of the measured object's surface in direct line of sight if they do not adhere to epipolar constraints or do not match in time.
            For each reference pixel of the primary event camera, any subpixel on the corresponding epipolar line in the secondary event camera's sensor plane can potentially hold a simultaneous stimulus.
            At this point, all pairs of stimuli with epipolar consistency and temporal coincidence are matched, potentially creating ghost points from wrong matches.
            The resolution of this ambiguity is the next subsection's topic.
            We use the \emph{OpenCV} framework~\cite{opencv} for obtaining calibrated pinhole models for the pair of event cameras including distortion modeling and correction.
            To interpolate a subpixel stimulus on the epipolar line in the secondary event camera, we model the motion of a moving image of a contrast feature, such as the projected contrast edge or moving edges of an object, in the image plane of the secondary event camera and predict a column for a time
            \begin{equation}
                c(t)=v_\mathrm{im}\left(t-t_{\mathrm{im},0}\right)
                \quad
                \overset{v_\mathrm{im}\neq0}{\Leftrightarrow}
                \quad
                t(c)=\frac{c}{v_\mathrm{im}}+t_\mathrm{im,0}
                \label{eq:contrast-edge-model-column-over-time}
            \end{equation}
            with pixel column $c$ along the epipolar line, time $t$, image velocity $v_\mathrm{im}$, and time $t_{\mathrm{im},0}$ when the contrast edge's image passed over the $0$-th column.
            The high-level workflow of the correspondence search is laid out in Supplement 1, Sec. \ref{section-matching-algorithm}, resulting in the set $l_\mathrm m = \left\{((r_{\mathrm p},c_{\mathrm p}),(r_{\mathrm s}, c_{\mathrm s}))\right\} \subsetneq \mathbb N^2\times\mathbb R^2$ of pairs of a primary pixel $(r_{\mathrm p},c_{\mathrm p})$ and corresponding secondary subpixel $(r_{\mathrm s}, c_{\mathrm s})$.

            The uncertainty of a selected corresponding column in the secondary event camera depends on multiple factors.
            First, an uncertainty in the prediction of the epipolar line directly influcences which stimuli are presented as matching candidates.
            Second, temporal measurements of event camera pixels determine how well two neighboring pixels can distinguish between temporally successive stimuli from the moving image of the contrast edge.
            Third, even if the uncertainty of temporal measurements of the event camera pixels was constant, the contrast edge would still be located with higher accuracy at lower scanning frequencies:
            As the contrast edge's image's location (column $c$) is given as $c(t) = v(t-t_0)$ (see Eq. \ref{eq:contrast-edge-model-column-over-time}), the time-related uncertainty in selecting a corresponding column $\sigma_c=\left\vert\partial_t \,c(t)\right\vert\sigma_t = v\sigma_t$ scales with velocity $v$ which is proportional to the scanning frequency.
            Uncertainty in reconstructed 3D coordinates directly depends on uncertainty in selecting a corresponding column.

            4D points are built from spatial and temporal coordinates of matching stimuli in the set $l_\mathrm m$.
            The matching coordinates are undistorted by the known intrinsic calibrations of both cameras and then triangulated via the calibrated camera matrices and extrinsic parameters.
            (During matching, we are working on the original distorted pixel raster of the raw event measurements to avoid the problem of handling non-integer spatial coordinates of raw events.)
            Resulting 4D points $q=(x,y,z,t)$ contain the triangulated spatial coordinates and the timestamp of the given stimulus of the reference pixel.

        \subsection{Modeling the projector for filtering 4D points}
        \label{sec:contrast-edge-model}

\begin{figure}
                \centering
                \includegraphics{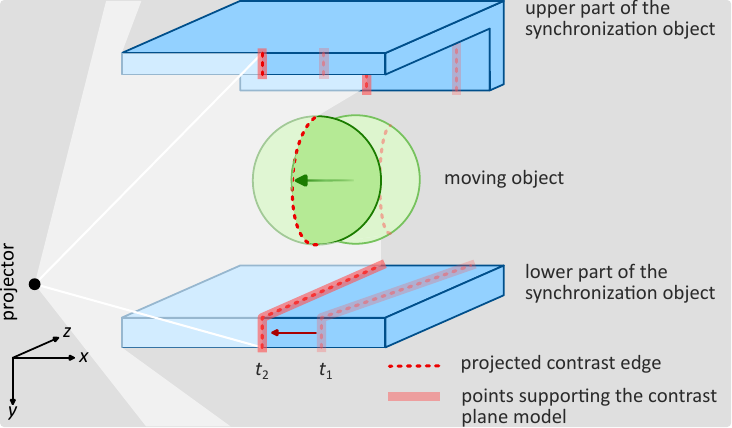}
                \caption{
                    Scene with a sphere (green) moving between parts of a clock target (blue).
                    The rotating contrast plane from the projector induces the contrast edge (red) on sphere and clock target where it intersects with their surfaces.
                    The contrast plane model's parameters emerge from fitting it to reconstructed 4D points on the clock target's surfaces.
                    False matches from correspondence search result in 4D points which are inconsistent with the contrast plane model.
                    After filtering, only 4D points that originate where and when the projector sampled the object's surface are retained.
                }
                \label{fig:clock-target-principle}
            \end{figure}

            Predicting the light source's behavior allows to hypothesize which reconstructed 4D points have been sampled by the projector and discard those which have not.
            This also resolves the ambiguity of a stimulus in a pixel of the primary camera being matched with multiple stimuli at different subpixels in the secondary camera (along the corresponding epipolar line), i.e. it removes ghost points.
            The light source's model is based on the projection principle of the previously published approach~\cite{Freitag25}. It predicts a plane that represents the transition between the brighter and darker level of illumination.
            This plane's intersection with the objects' surfaces is the contrast edge that is observed by the two event cameras.
            The plane rotates around an axis that runs through the projector's center of projection (on the measurement volume's side of the lens).
            It rotates with constant angular velocity, which is an approximation. Even with a perfectly rotating mask wheel and pure pinhole projection the plane only moves with approximately constant angular velocity at small angles close to the projector's optical axis.
            However, this approximation proved sufficient in our setup when dividing up a scan into multiple temporal slices, each slice being calibrated independently.
            A vanishing angular velocity would cover a special case to that of classical conveyor belt laser line scanners except for those not detecting additional signals from moving contrast features.
            In total, our model has $6$ parameters, $ 2 $ for fixing the rotational axis' position on the $xz$ plane (see Fig.~\ref{fig:clock-target-principle}), $ 2 $ for its orientation, $ 1 $ for the angular velocity and $ 1 $ for the temporal offset (the time at which the contrast edge passes a reference angle).
            All parameters are defined relative to the world coordinate system of the 4D points.
            Thus, our model simulates an approximate rotating contrast (half) plane.

            We optimize our analytical model, i.e. fit it to a subset of reconstructed 4D points, using \emph{GENO}~\cite{Laue2019,Laue2022}.
            Our setup (see Sec. \ref{sec:experimental-setup}) does not come with hardware synchronization of the projector, i.e. at first, it is unknown at which time during a measurement the contrast plane was oriented how in the measurement volume.
            To get reliable space-time samples of the contrast plane, we use a static clock target (see Fig.~\ref{fig:clock-target-principle}).
            4D points reconstructed from its surface make up the subset of points to which the analytical model of the contrast plane is fitted.
            Since we cannot rely on hardware temporal synchronization between the event time scale and the projector, we determine scan intervals in post-processing as described in Supplement 1, Sec. \ref{section-scan-separation}.
            Once scans are separated and contrast plane parameters are found for each slice of a scan, we use the model to classify 4D points, whether they were likely stimulated by the contrast edge or not.

        \subsection{Compensating for motion}

            After 4D reconstruction and filtering with the contrast plane's model, the resulting 4D points $Q_\mathrm{flt}\subseteq\mathcal P\!\left(\mathbb R^4\right)$ contain rolling-shutter-like distortion.
            This is because different parts of a moving object's surface are sampled at different times.
            In the case of motion that consists of a translation only, reconstructed 4D points are distorted in space by a displacement vector $\Delta \bm r\!\left(t\right)$ from the position at time $t_0$.
            (In our experiments we only model uniform linear translations of objects without rotations for simplicity. However, the model for motion compensation may have arbitrary nonlinearity in time and include rotations.)
            Undistorting these 4D points can be done by moving each 4D point back along the object's trajectory until all 4D points belong to the common moment in time $t_0$:
            \begin{equation}
                \left(\bm r_i,t_i\right) \mapsto \left(\bm r_i - \Delta \bm r_{t_0}\!\left(t_i\right),t_0\right)
            \end{equation}
            Then, the object's shape is undistorted and its position (and perhaps orientation) is that where the object was during the measurement at time $t_0$.

\begin{figure}[h]
                \centering
                \includegraphics[width=\linewidth]{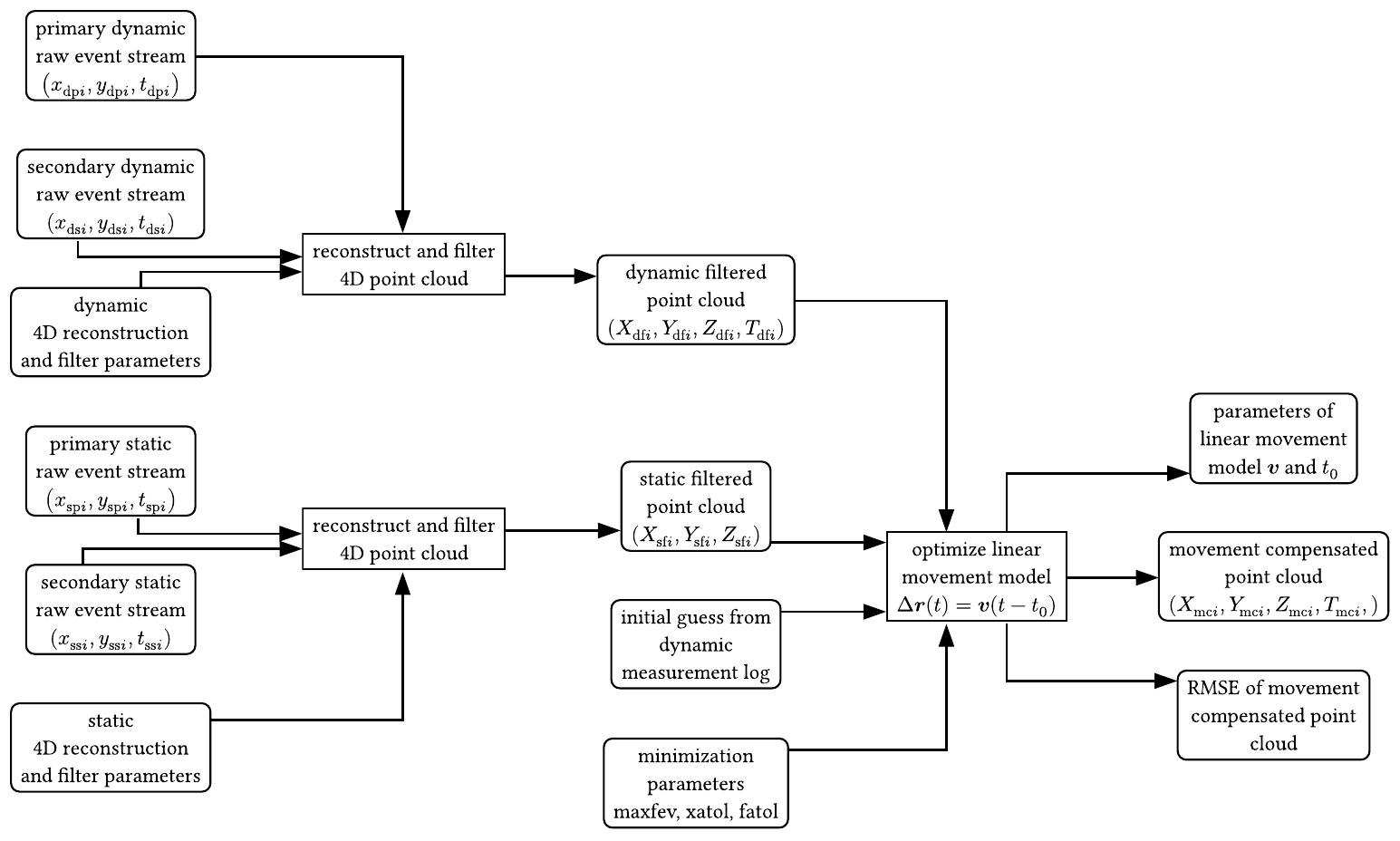}
                \caption{
                    Diagram that shows how motion in an event-based dynamic point cloud is compensated by means of a static reference.
                }
                \label{fig:displacement-model-diagram}
            \end{figure}

            As a proof of concept, we implemented solely a model for constant linear motion, i.e., $ \Delta \bm r \! \left( t \right) = \bm v_\mathrm{mot} \left( t - t_{\mathrm{mot},0} \right) $ with three-dimensional velocity vector $ \bm v $ and temporal offset $ t_{\mathrm{mot},0} $.
            This model matches the form of motion of our experiments.
            In order to obtain the parameters of motion, for a proof of concept and evaluative purposes we require a static ground truth point cloud $P_\mathrm{ref}\subseteq\mathcal P\!\left(\mathbb R^3\right)$ of the object of interest.
            It is positioned and oriented such that it is consistent with one moment in time of the trajectory in the dynamic measurement.
            In a second step, we optimize $\bm v_\mathrm{mot}$ and $t_{\mathrm{mot},0}$ such that the resulting undistorted 4D point cloud of the moving object is maximally similar to that of the static measurement.
            To do that efficiently, we build a 3D binary tree~\cite{Maneewongvatana99} of the static object implemented in Scipy~\cite{SciPy2020} and compute residuals as the distances of dynamic points to closest static points by querying the tree.
            The objective of the optimization is to minimize these residuals.
            This is not a differentiable objective function, because differentiability breaks when tiny displacements of dynamic points change their closest static counterpart.
            For that reason, we use the Nelder-Mead method implemented in Scipy~\cite{SciPy2020}.
            As a result, we obtain the parameters $\bm v^\star_\mathrm{mot}$ and $t_{\mathrm{mot},0}^\star$:
            \begin{equation}
                \bm v^\star_\mathrm{mot}, t_{\mathrm{mot},0}^\star
                =
                \underset{
                \substack{\bm v_\mathrm{mot}\in\mathbb R^3  \\
                         t_{\mathrm{mot},0}\in\mathbb R\;\;\,}
                }{\mathrm{arg\,min}}
                \sum\left\{
                    \underset{\bm p_\mathrm{ref}\in P_\mathrm{ref}}{\mathrm{min}}
                    \left\Vert
                        \bm \pi_{xyz}\!\left(\bm q_{\mathrm{flt}}\right)-\Delta \bm r\!\left[
                            \pi_t\!\left(
                                \bm q_{\mathrm{flt}}
                            \right)
                        \right]
                        -
                        \bm p_\mathrm{ref}
                    \right\Vert^2
                \mid
                    \bm q_{\mathrm{flt}}\in Q_\mathrm{flt}
                \right\}_\alpha
                \label{equation-motion-estimation}
            \end{equation}
            with $\bm\pi_{xyz}((x,y,z,t))=(x,y,z)$ and $\pi_t((x,y,z,t))=t$ and the value $0<\alpha\le1$ representing a quantile cutoff of residuals such that only the smallest $\alpha \cdot 100\%$ of residuals are taken for the outer minimization for robustness.
            The $\alpha$ cutoff is necessary because the static and motion-compensated point clouds don't completely overlap.
            On the one hand, the dynamic point cloud might reveal parts of the scene that were outside of the field of view or shaded in the static case.
            On the other hand, the same parts of the the static and dynamic surfaces are intersected at different plane angles, resulting in steep slopes being reached in one, but missed in the other point cloud.
            Therefore, the $\alpha$ cutoff ensures that points from such disjoint surface parts are ignored together with the larger residuals of actual common surface sections.
            For each motion-compensated point $\bm{p}_\mathrm{flt}$, the inner minimisation predicts the motion-compensated point by subtracting the predicted displacement $\Delta\bm{r}$.
            It contributes the squared distance of the closest ground truth point $\bm p_\mathrm{ref}$ to the sum.
            This is realized efficiently with the 3D binary tree of the static ground truth point cloud $P_\mathrm{ref}$.
            Fig.~S\ref{fig:displacement-model-diagram} illustrates our workflow for estimating and compensating motion.
            This is only one of many possible ways to estimate an object's motion. Our approach is designed as a proof of concept. Due to its reliance on ground truth data, it can serve as a benchmark against which other methods can be tested.
            Other models are possible, such as a model of free-fall with angular momentum could predict the motion of falling parts.
            Even model-less scenarios possible, for instance from a robot arm's head's trajectory and therefore the trajectory of a carried part is known.
            A known trajectory removes the necessity for estimating motion with the precision of the known trajectory, spilling over into the that of the motion-compensated point cloud.

        \subsection{Comparing frame- and event-based 4D reconstructions}
        \label{section-comparing-frame-and-event-based-4d-reconstructions}

            Choosing a frame-based 4D sensor as comparative modality and designing the comparative processing pipeline relied on multiple factors.
            First, we process raw measurements without any additional information of scene dynamics up until the 4D reconstruction.
            This is done to reveal the fundamental difference between both modalities in how temporal information is acquired during a scan's duration.
            In the frame-based case, a pixel measures a surface element's coding during the entire scan (scan-level temporal resolution) while in the event-based case, the coding and measurement is reduced to only a small fraction of the scan's duration (subscan-level temporal resolution).
            Scanning frequency in the event-based case refers to the inverse of the time it takes for two consecutive contrast edges to pass over the same static point in the measurement volume.
            In the frame-based case, scanning frequency denotes the inverse of the time it takes to project a complete set of patterns (10 in the dynamic measurements).
            Second, because the subscan temporal resolution in the event-based case does not depend on scene geometry nor forms of motion, we also rejected frame-based motion compensation strategies which are limited to certain scene geometries, such as not allowing for discontinuities, and models of motion.
            We chose a state-of-the-art frame-based 4D sensor which can handle discontinuities and arbitrary forms of motion.
            It illuminates a scene with a series of aperiodic sine patterns per scan using a GOBO projector \cite{HEIST201690, Heist2018}.
            Third, after 4D reconstruction, we apply the same model of motion to both modalities.
            Fourth, the frame-based and event-based 4D sensors measure the same dynamic scenes at the same time.
            While other designs and pipelines are possible, we chose this approach to highlight the explicitly subscan-resolving nature of event-based measurements with sparse sequential sampling.

\begin{figure}
                \centering
                \includegraphics[width=0.8\linewidth]{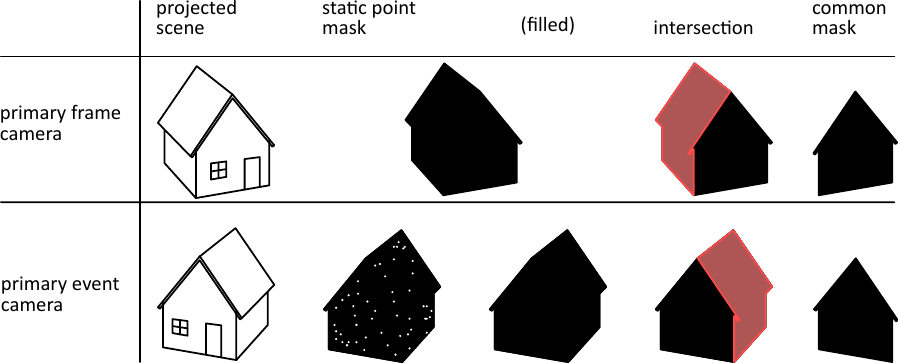}
                \caption{Illustration of static mask generation. First, 3D points of the static measurement are projected into their respective modality's primary camera (\textbf{first column}). If a pixel has seen a 3D point, it joins the mask. In the event-based case, due to the probabilistic nature of event cameras, that leads to holes in the mask (\textbf{second column of second row}), which need to be filled (\textbf{third column}) to provide a fair comparison to the frame-based case. To compute the intersection from both perspectives (\textbf{fourth and fifth columns}), points are also reprojected into the other modality's primary image plane and only mask pixels are retained that are also within the other modality's mask.}
                \label{figure-mask-generation}
            \end{figure}

            Motion-compensated reconstructions from both modalities are compared in terms of deviation of recovered velocity, spatial accuracy of points and completeness.
            For that purpose, we measure a highly accurate 3D point cloud as ground truth with the frame sensor.
            For a measurement of given scanning frequency and object velocity, accuracy and completeness are evaluated based on masks as shown in Fig. \ref{figure-mask-generation}.
            These masks limit the primary image plane of each sensor to pixels that have seen both, at least one static frame-based and at least one static event-based point.
            Completeness is the ratio of pixels that have seen a valid dynamic point to the number of pixels in the respective static mask.
            Only dynamic points which are closer than a threshold are counted as valid points.
            This threshold is determined by repeated frame- and event-based static measurements and reconstructions.
            For each modality, the 99th percentile of residuals to the ground truth serve as calibrated threshold for valid points counting into the completeness ratio.

            Accuracy of a dynamic motion-compensated point cloud is defined as the median of the distances (residuals) of motion-compensated points to the closest point in the ground truth point cloud.
            Only dynamic motion-compensated points that project on pixels which have also seen a static point are considered for accuracy.
            Otherwise, large residuals from points with no static counterpart due to a lack of overlap between the static and dynamic reconstructed surface distort accuracy.
            In the event-based case, the mask of pixels has to be the intersection of static and dynamic-hole-filled mask (see Fig.~\ref{figure-mask-generation}).
            Even with this masking, significant subscan motion causes masked static and dynamic motion-compensated points to contain non-overlapping parts of the object's surface.
            This is why the median instead of a root mean square is chosen to represent accuracy.

        \subsection{Geometrical and temporal calibration}
        \label{section-geometrical-and-temporal-calibration}

            We deviate from our previous approach to calibration~\cite{Freitag25}, which was limited by the \emph{metavision mono calibration recording} tool by Prophesee.
            The tool requires all rows and columns of the calibration pattern to be visible completely in both fields of view in all poses.
            We still use blinking chessboard pattern on a screen, i.e. blinking white squares and static black squares.
            However, now the pattern is much larger and completely covers the fields of view of both event cameras in all poses with some corners visible only in one of the field of view.
            Circular markings in the pattern's center mark the corners' coordinate system.
            For each pose, the blinking pattern is observed by both event cameras for a certain "exposure time".
            We assume that half of the pixels have seen white squares and the other half have seen black squares.
            Therefore, each event stream (one for each pose and camera) is converted to a binary frame by first computing a list of event counts per pixel and then taking the median of counts as threshold (Supplement 1, Fig.~\ref{fig:calibration-binary-frames}).
            
            The same poses are observed by the frame sensor which illuminates the checkerboard pattern with its projector, revealing the original pattern with many averaged frames.
            This joint calibration process produces corresponding marker measurements suitable to reconstruct a Helmert transformation ~\cite{helmert1880} from the frame sensor's to the event sensor's coordinate system.
            Based on both 4D sensors having seen the same calibration target poses, it is possible to identify corresponding 3D coordinates of each marker points in the coordinate systems of both stereo sensors.
            Translation, rotation and scaling between both sensors' coordinate systems are found by minimizing the pair-wise distance between each marker point in the event sensor's coordinate system and its corresponding counterpart transformed from the frame sensor's coordinate system.
            The resulting relation between both sensors' coordinate systems is used to transform the frame-based ground truth point cloud to the event sensor's coordinate system.
            
            A temporal calibration, as outlined in Supplement 1, Sec. \ref{supplement-section-temporal-calibration}, recovers mean inter-camera latency as a function of scanning frequency.
            Stimulus timestamps are corrected by this mean latency of time measurements between cameras before being passed to the correspondence search algorithm of Sec. \ref{sec:matching}.
            Furthermore, the temporal calibration yields an upper bound for uncertainty (jitter) in temporal measurements between the two event cameras which is used for $\sigma_t$ in Sec. \ref{sec:matching}.

    \section{Experimental Setup}
    \label{sec:experimental-setup}

\begin{figure}
            \centering
            \includegraphics[page=1,width=\linewidth]{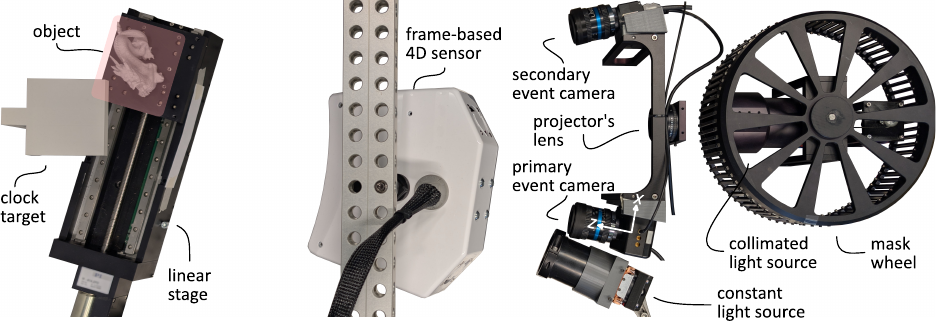}
            \caption{
                Our experimental setup with optical components and controlled dynamic scene.
            }
            \label{fig:experimental-setup}
        \end{figure}

        We extended the setup used in~\cite{Freitag25} with an improved projector, a new linear stage for controlled motion (see Fig.~\ref{fig:experimental-setup}), a clock target for projector synchronization, and a frame-based sensor for comparative measurements.
        Tab.~\ref{table-optical-and-mechanical-parameters} displays relevant geometrical and optical parameters of the experimental setup while we use the same bias parameters for the event cameras as reported in~\cite{Freitag25}.
        The projector is equipped with an improved mask wheel with high rotational stability, which results in a higher depth of field stability of the projected contrast edges.
        Additionally, there are more masks / windows, yet, only the projected image of one mask / window fits into the intersection of both cameras' fields of view.
        Thus, there are only two contrast edges of opposite polarities in the measurement volume.
        The cameras are configured such that they only detect OFF events, i.e. only one of the two visible contrast edges.
        In order to create controlled motion in the measurement volume, we added a linear stage.
        We tilted it within the possible limits of the our clock target such that it also includes a motion component in $z$ direction.
        The frame-based 4D sensor is optimized for light around near-infrared (NIR) light, which is emitted by its GOBO projector~\cite{HEIST201690} and for which the cameras with filters are sensitive.
        By equipping the event cameras with shortpass filters, the event 4D sensor and frame 4D sensor are completely decoupled spectrally and can measure the same scene without interfering in each other's signals.

        \def\SetupImagesHeight{6cm}

        \begin{table}
            \caption{Relevant optical and geometrical parameters of the experimental setup.}
            \centering
            \includegraphics[width=\linewidth]{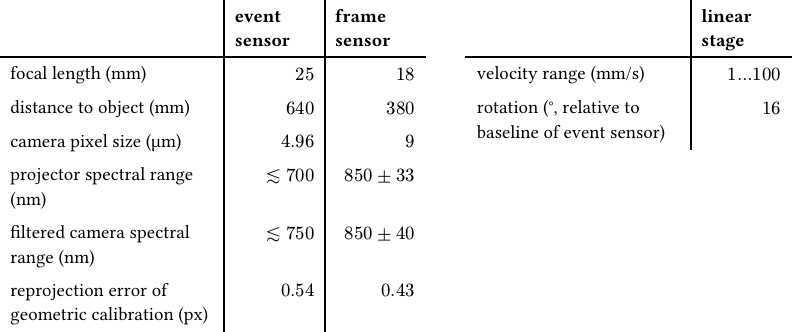}
            \label{table-optical-and-mechanical-parameters}
        \end{table}

    \section{Results and discussion}
    \label{sec:results}

        First, we present visual examples of multiple objects that were measured with significant subscan-motion and their motion-compensated point clouds.
        Second, we show a systematic comparison of the event- and frame-based 4D sensors as they measured the same object under various scanning frequencies and object speeds regarding reconstructed velocity, accuracy, and completeness.

        \subsection{Series of dynamic scenes with significant subscan motion}

\begin{figure}
                \centering
                \includegraphics[width=\linewidth]{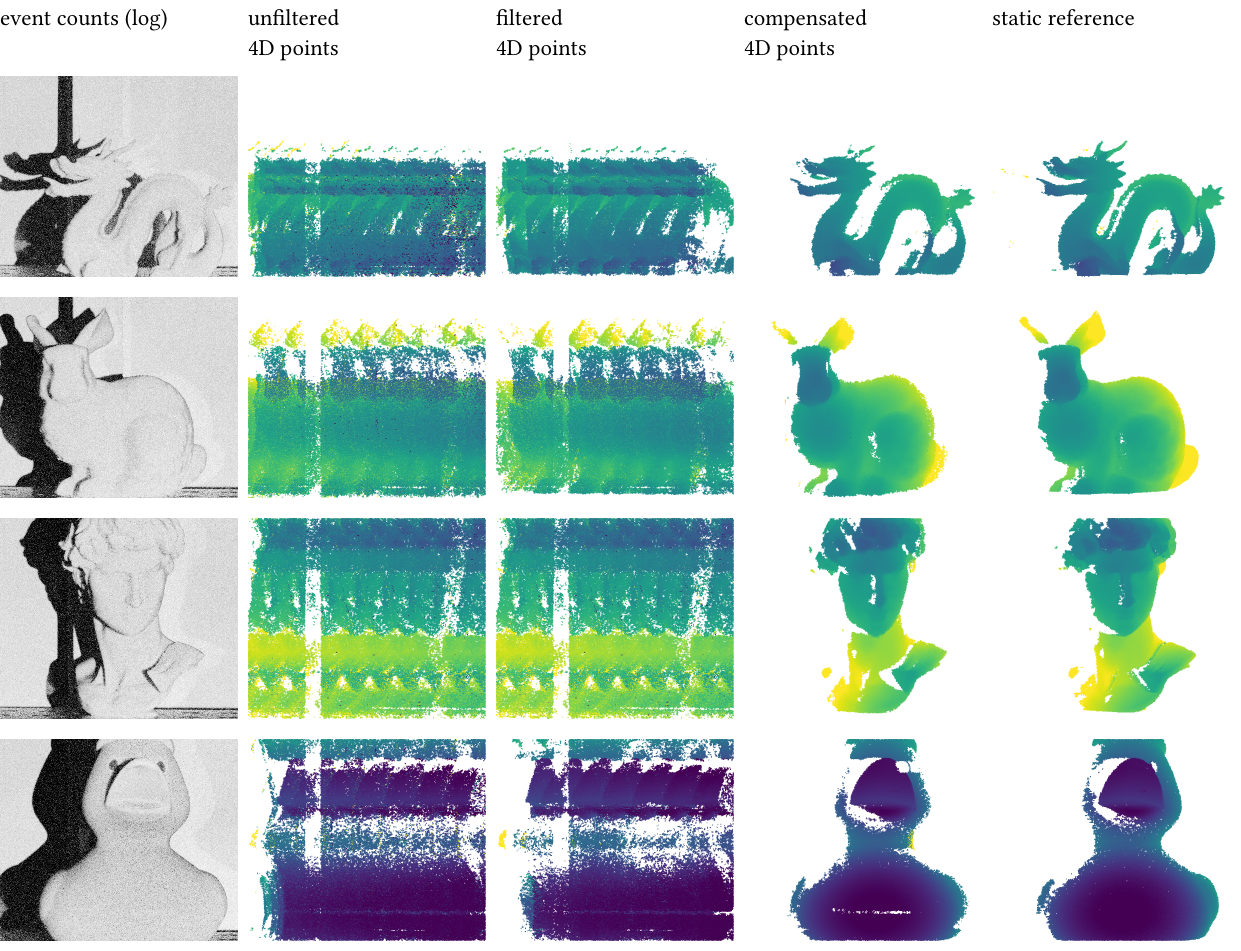}
                \caption{
                    Visualization of events and reconstructions of four different objects across various stages of the reconstruction from the primary event camera's perspective.
                    \textbf{First column}: Each pixel of the images is colored according to the aggregated logarithm of its event counts.
                    \textbf{Second column}: Raw Dynamic 4D points after correspondence search and triangulation.
                    Color signifies depth.
                    \textbf{Third column}: Dynamic 4D points after filtering by contrast plane model.
                    \textbf{Fourth column}: Motion-compensated 4D point cloud.
                    \textbf{Fifth column}: Event-based static reference for visual comparison.
                }
                \label{fig:object-series}
            \end{figure}

            We ran four different objects past the event-based 4D sensor at a speed of $25\,\mathrm{mm/s}$ while scanning at $2.5\,\mathrm{Hz}$. The result is presented in Fig.~\ref{fig:object-series}, showing faithful reconstructions compared to static measurements despite significant subscan motion.
            Objects were placed between $609\,\mathrm{mm}$ and $693\,\mathrm{mm}$ from the sensor, resulting in object speeds of $193^{+13}_{-12}\,\mathrm{px/s}$ or $77.4^{+5.3}_{-4.7}\,\mathrm{px/scan}$, breaking the assumption of quasi-stasis.
            Per-object distortions are about $35$ to $40$ pixels (see Fig. S\ref{fig:subscan-motion}) as they don't cover the full common field of view and a scan's duration contains a "dead period" after one contrast edge leaves the common field of view and before the next one enters it.
            For visualisations of object-motion-induced additional stimuli and subscan motion, see Supplement 1, Sec. \ref{supplement-section-details-from-the-reconstruction-pipeline}.
    
        \subsection{Systematic comparison of frame- vs. event-based 4D sensor}

            An object was measured in 40 dynamic scenes with varied object velocity
            \begin{equation*}
                \bm{v}_\mathrm{mot}\in\left\{12.5,25.0,37.5,50.0,100.0\right\}\,\mathrm{mm/s}
            \end{equation*} and scanning frequency
            \begin{equation*}
                f\in\left\{1.25,2.5,3.33,5.0,10.0\right\}\,\mathrm{Hz}
            \end{equation*}
            Each dynamic scene was measured simultaneously with the event and frame sensor.
            The dragon, which is the most complex object (see Fig.~\ref{fig:object-series}), was chosen in order to create a challenging scene.
            Upon displacement, the dragon has a significant amount of surface elements, whose normal vectors are tilted significantly from the $z$ axis, causing significant local displacements in depth even if there was only pure object motion along the $x$ axis, i.e. along the baseline between the cameras.

            \subsubsection{Motion estimation and compensation}
    
                For each dynamic measurement, motion parameters were estimated for the event and frame reconstructed point cloud as defined in Eq. \ref{equation-motion-estimation}.
                Due to the nature of the scan-level temporal resolution of the frame-based modality, this motion compensation only has an inter-scan effect, inverting the object's displacement between scans.
                In contrast, the event-based subscan-level temporal resolution enables this motion compensation to correct the in-scan rolling-shutter-like effect as well as inter-scan displacement.
                Without distortions, one would expect the reconstructed velocity to be approximately equal to the velocity as commanded to the linear stage.
                However, the frame sensor seems to have problems at low scanning speeds as well as at higher scanning speeds when object speed increases (see Fig.~\ref{figure-results-velocity-deviations}).
                Then, deviations in reconstructed velocity increase towards the same order of magnitude as the velocity itself. In contrast, in most instances of the event-based sensor, the deviation in reconstructed velocity stays within $10\%$ of the commanded velocity.
                We attribute better velocity estimation in the event-based case to 4D reconstruction itself producing valid 4D points that produce a better fit to the ground truth reference in Eq.~\ref{equation-motion-estimation}.

                \def\matricesDiagramsScale{0.56}
                \begin{figure}
                    \centering
                    \includegraphics[scale=\matricesDiagramsScale, page=3]{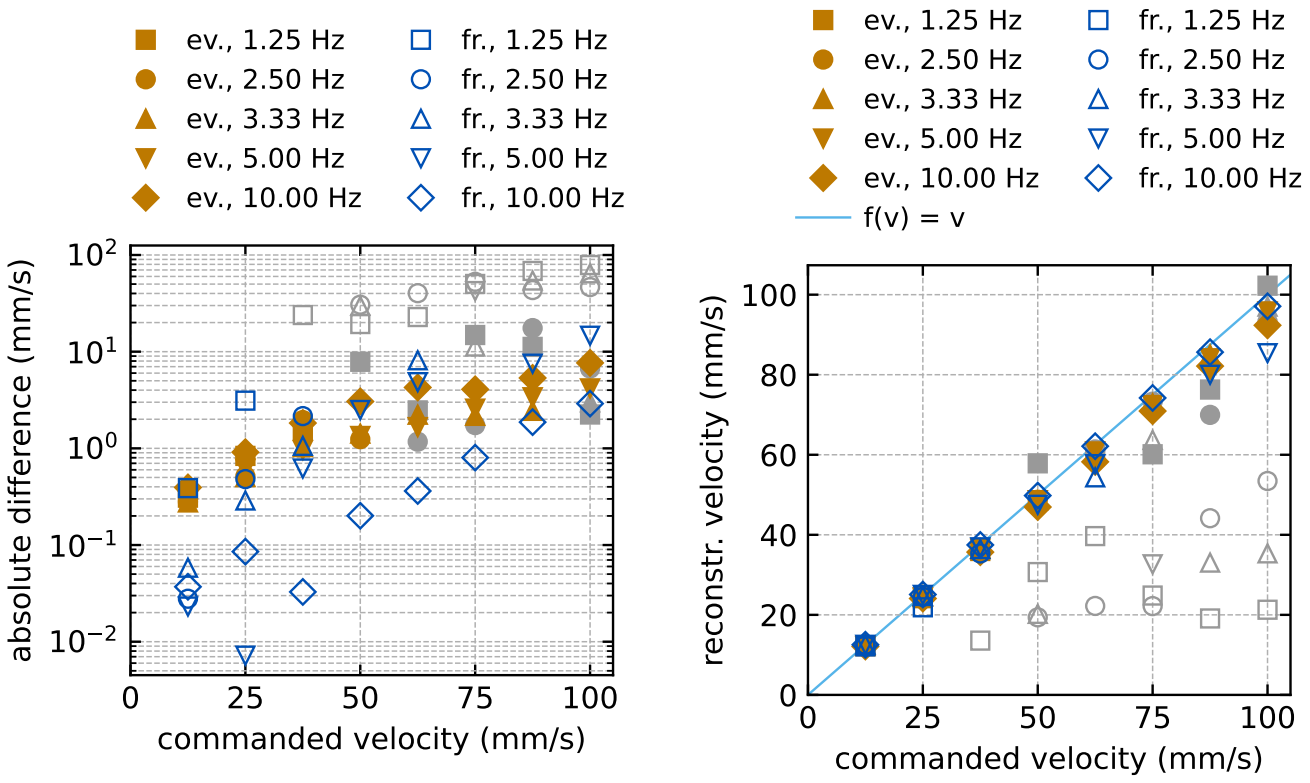}
                    \caption{Comparison of event-based and frame-based measurements with varied scanning frequency (horizontal axis of matrices) and object velocity.
                    Colored cells in the first two tables show the absolute deviation of reconstructed velocity to commanded velocity as in the left diagram.
                    Light gray boxes with gray numbers indicate values with completeness below $0.1$ as do gray points in the diagrams.
                    The additional ratio table visualizes where the event sensor excels over the frame sensor (green) and where it falls short (red).
                    The right diagram shows absolute values of reconstructed velocities over commanded velocities and the ideal model if there was no deviation.}
                    \label{figure-results-velocity-deviations}
                \end{figure}

            \subsubsection{Agreement with static reference}

\begin{figure}
                    \centering
                    \includegraphics[scale=\matricesDiagramsScale, page=1]{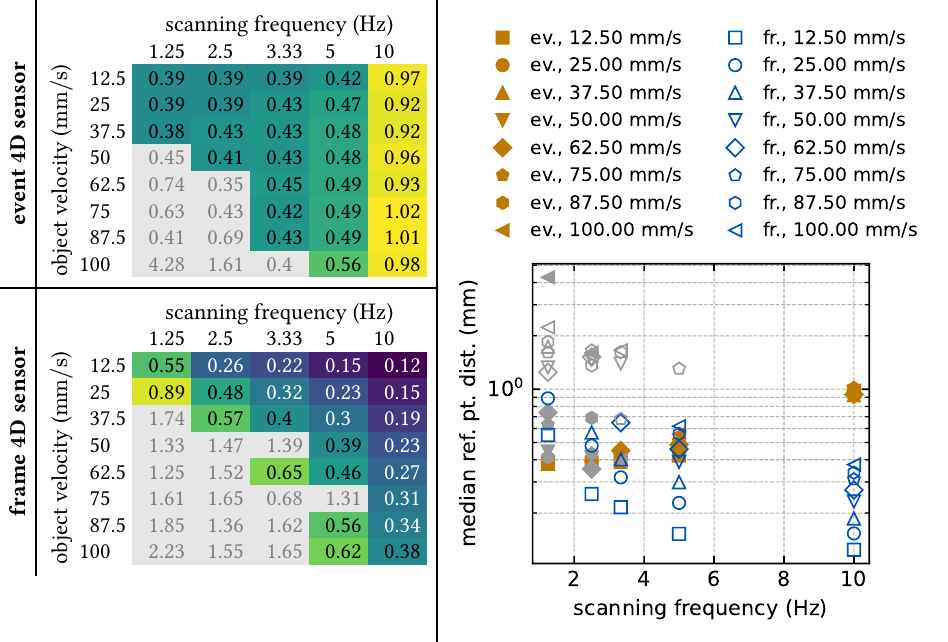}
                    \caption{Median of residuals of motion-compensated point clouds to the static ground truth point cloud.}
                    \label{figure-results-median-of-residuals}
                \end{figure}

\begin{figure}
                    \centering
                    \includegraphics[scale=\matricesDiagramsScale, page=2]{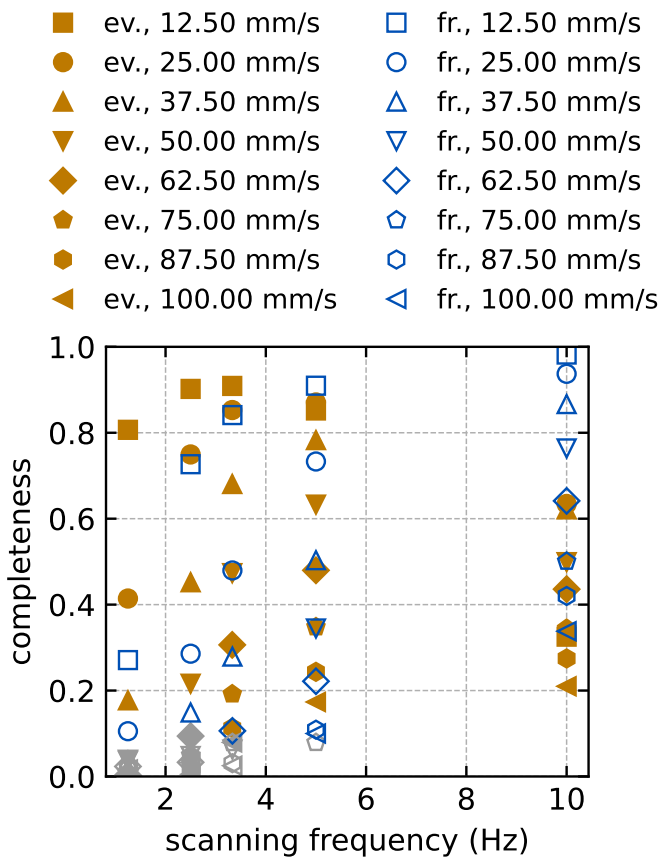}
                    \caption{Completeness of reconstructed point clouds, again with direct comparison by a ratio table.}
                    \label{figure-results-completeness}
                \end{figure}

                The systematic comparison between the event- and frame-based 4D sensors at various scanning frequencies and object speeds is presented in Fig.~\ref{figure-results-velocity-deviations}, Fig.~\ref{figure-results-median-of-residuals}, and Fig.~\ref{figure-results-completeness}.
                For a precise static reference, the object was coded in a static position with $128$ patterns and measured with corresponding $128$ frames per camera.
                This is for ground truth only, not for the dynamic measurements which are configured at 10 patterns per scan.
                To test repeatability of this static frame-based measurement, this measurement was done seven times and, for each pixel, the standard deviation in depth was evaluated, resulting in an RMSE of $36\,\text{µm}$ at the 99th percentile.
                (This only answers for reproducibility, not for reproduced systematic errors.)
                This static ground truth point cloud is transformed to the event coordinate system via a Helmert transform (see Sec. \ref{section-geometrical-and-temporal-calibration}).
                Its uncertainty is $330\,\text{µm}$ RMS of residual distances of $3928$ 3D marker points that have a corresponding partner in each coordinate system.
                
                The reconstructed results show that the frame-based 4D sensor's accuracy, expressed as the median of residuals to the static reference, strongly deteriorates towards lower scanning frequencies and higher object speeds.
                We attribute this to the loss in temporal resolution which scales with a scan's duration.
                In contrast, the event-based 4D sensor improves towards lower scanning speeds and remains relatively constant towards faster object speeds.
                In the event-based case, this can be explained by the sparse scanning with high sub-scan temporal resolution (see Sec. \ref{sec:matching} and Supplement 1, Sec. \ref{supplement-section-temporal-calibration}).
                
                Both sensors tend to measure most completely with low object speeds and high scanning rates.
                The event-based 4D sensor seems to excel in keeping up completeness towards lower scanning frequencies and higher object speeds before a strong drop towards highest object speeds and lowest scanning frequencies.
                A possible cause for this drop is not adapting the high-pass filter bias setting, which likely suppresses low-frequency signals from the slowly sampling contrast edge.
                As we kept bias parameters constant for all measurements, we expect potential for improving event-based measurements at the lowest scanning rates by tuning bias parameters.

                When defining lower deviation in reconstructed object velocity, lower median residuals and higher completeness as superior, then the event-based 4D sensor excels in the areas of interest, i.e. scanning slowly while significant object speeds are allowed.   
                
                When considering results above 10\% completeness, most event-based results range from two thirds to more than three times the completeness of the frame-based measurements.

    \section{Conclusions}
    \label{sec:conclusions}

        This work demonstrates multiple conceptual and experimental innovations.
        First, we showed that a sparsely sampling stereo event-based 4D sensor behaves fundamentally different compared to parallely sampling frame-based 4D sensors.
        Towards lower scanning frequencies, a frame-based sensor looses while its event-based counterpart gains accuracy due to differences in how temporal resolution emerges from their principles of measurement.
        
        Second, we showed that the event-based high subscan temporal resolution allows to directly invert rolling-shutter-like distortions with motion models in $xyzt$ space on already reconstructed accurate 4D points.
        Frame 4D sensors, in contrast, must implicitly model motion into the reconstruction process, resulting in limitations in allowed forms of motion.
        Therefore, the event-based 4D sensor is the more general one for the regime of low scanning frequencies and high object velocities.
        While we only showed motion-compensation on constant linear motion, we argue that the explicit nature of motion models in the event-based case allow for a straight-forward extension to arbitrary models of motion.
        This opens up event-based 4D sensors as competitors for frame-based 4D sensors in the low scan-rate regime with significant subscan motion.
        This is advantageous when high scanning rates (and high-speed cameras) are too expensive or complex to integrate in an inspection process.
        
        Third, our approach to motion-compensation produces transformed dynamic point clouds that can be directly compared to a static reference.
        We thus contribute a method to quantitatively evaluate accuracy of dynamic event-based measurements, which we also applied to scenes with various object speeds, measured under various scanning frequencies.
        
        Fourth, motion compensation also made our event-based 4D measurements comparable to frame-based 4D measurements, resulting in the first direct quantitative comparison of the two modalities on dynamic scenes.
        
        Our motion estimation based on a ground truth static reference is a placeholder for application-specific ways to infer motion.
        It is promising to be adapted to using different models, e.g. objects in free fall and rotation, obtaining motion from a robot's trajectory, or infering motion from those events that are caused by contrast features of the moving object(s).
        Thus, our results are hoped to be seen as the opening of the door to event-based active photogrammetry with strong subscan motion.
        
        With a focus on methodological aspects, we only minimally explored the parameter space of our event-based 4D sensor.
        Optimization of the event cameras' pixels' contrast thresholds and low- and high-pass filtering in interaction with light source parameters might improve the temporal resolution, allowing for higher scanning rates.
        We expect that improvements to the reconstruction workflow could allow to reach real-time performance.

    \begin{backmatter}

        \bmsection{Funding}

            Bundesministerium für Forschung, Technologie und Raumfahrt (13N16890); Thüringer Aufbaubank (FGR 0060 KI-supER).
        
        \bmsection{Acknowledgements}

            We would like to thank Ingo Gebhardt and William Grawe for constructing the high precision mask wheel and Martin Huber and his team at the workshop for precision engineering at the Faculty of Physics and Astronomy of the Friedrich Schiller University Jena for manufacturing it.
            We also thank Kevin Srokos and Lucas Schöps for their support in integrating the frame-based sensor for the comparative measurements.

        \bmsection{Disclosures}

            The authors declare no conflicts of interest.

        \bmsection{Data Availability Statement}

            Data underlying the results presented in this paper are available in Dataset ...
    
    \end{backmatter}
    
    \bibliography{bibliography_flat}

    \newpage

    \section{Supplemental materials}

        \subsection{Geometrical calibration}
        \label{supplement-section-geometrical-calibration}

\begin{figure}[h!]
                \centering
                \includegraphics[width=0.8\linewidth]{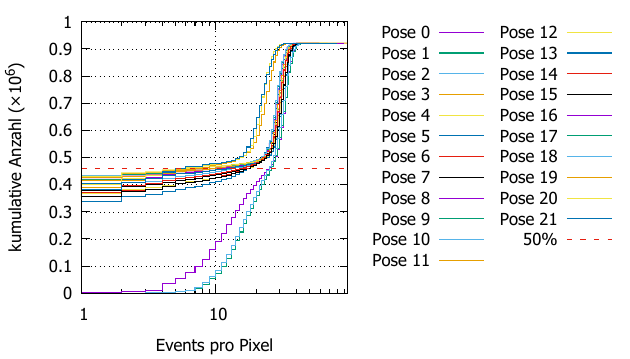}
                \caption{All poses of a checkerboard-patterned calibration target with cumulative distributions of event counts per pixel. The binary threshold (median) is represented by the dashed line.}
                \label{figure-calibration-event-count-distributions-and-median-threshold}
            \end{figure}

\begin{figure}[h!]
                \centering
                \includegraphics{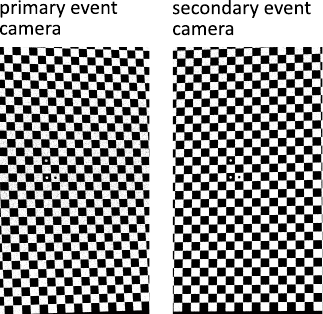}
                \caption{
                    Example of a pose of the blinking checkerboard measured by both event cameras.
                    The binary frames are a result of thresholding the event counts per pixel at the median count.
                }
                \label{fig:calibration-binary-frames}
            \end{figure}

            The challenge with event cameras is to obtain images that are compatible with existing algorithms for calibrating camera lens parameters and stereo epipolar geometry.
            We first measure a checkerboard pattern in various poses throughout the measurement volume.
            For each pose, the board is in a fixed position and illuminated with multiple flashes from a blinking LED of a smartphone.
            Both event cameras observe those blinks.
            We assume that dark pixels observing dark squares react with fewer events to the flashes than those observing white squares.
            Given that the entire fields of view of both event cameras are filled with the checkerboard pattern, we assume that half the pixels have seen black and half white squares.
            We therefore take the median of events per pixel as threshold to decide whether a pixel with the number of events it measured has seen a black or a white square (see Fig. \ref{figure-calibration-event-count-distributions-and-median-threshold}).
            Resulting binary images (see Fig. \ref{fig:calibration-binary-frames}) are then fed into an existing OpenCV-based \cite{opencv} calibration tool.

        \subsection{Temporal calibration}
        \label{supplement-section-temporal-calibration}

\begin{figure}[h!]
                \centering
                \includegraphics[page=2, width=\linewidth]{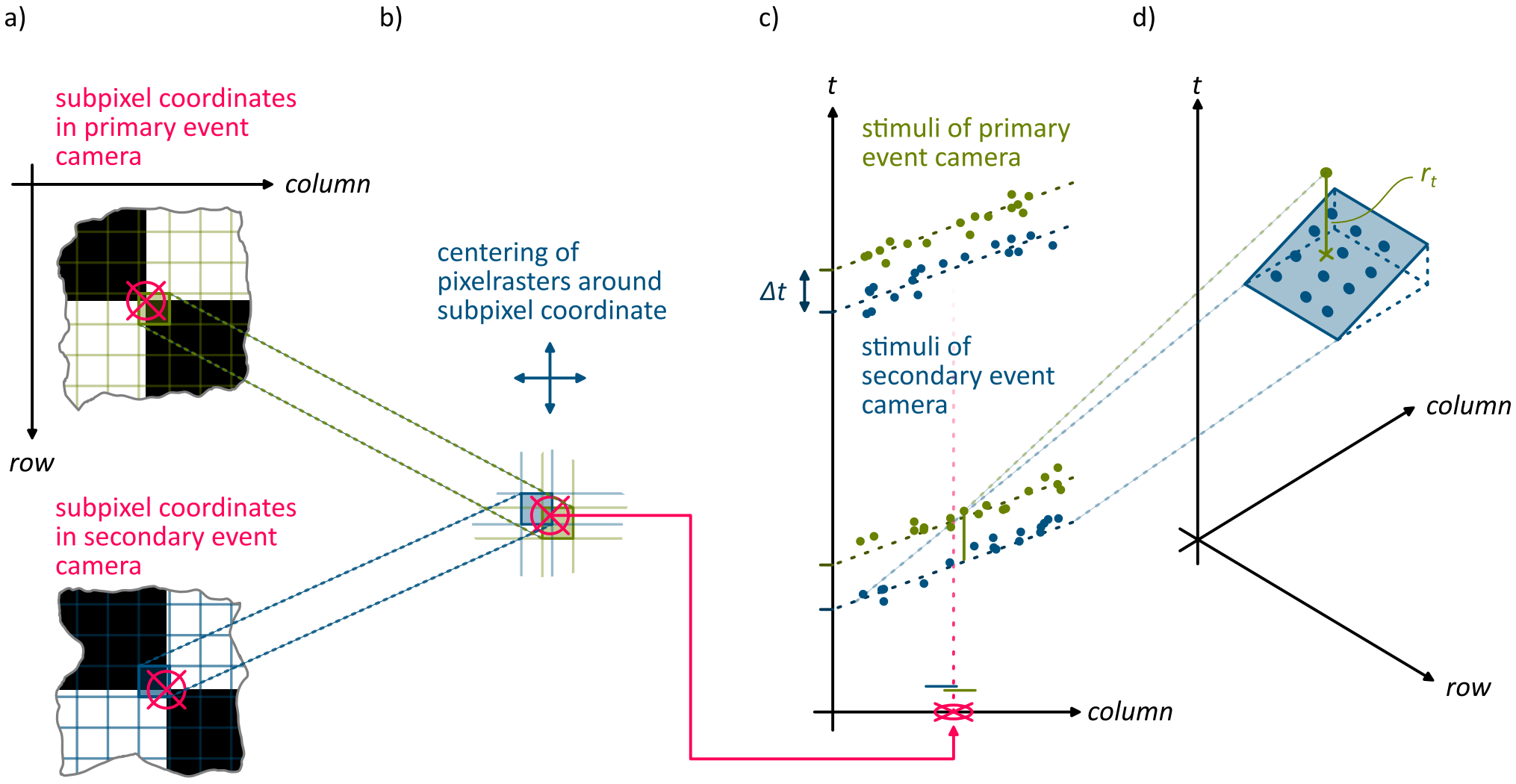}
                \caption{Visualisation of the temporal calibration process. \textbf{a)} 2D measurements of corresponding marker points in the image planes of both event cameras are searched. \textbf{b)} For each marker point, a $(2n+1)$ by $(2n+1)$ pixel environment around the central pixel of each image plane is centered such that the marker's subpixel coordinates are matched. \textbf{c)} The pixel environment's are aligned on the temporal axis. Each scan produces a space time plane of stimuli, which are displaced in time by the pixel-local latency between the cameras. \textbf{d)} Residuals $r_t$ between stimuli from one event camera and a temporally closest plane from the other camera are used to determine the displacement on the temporal axis.}
                \label{figure-temporal-calibration-principle}
            \end{figure}

\begin{figure}[h!]
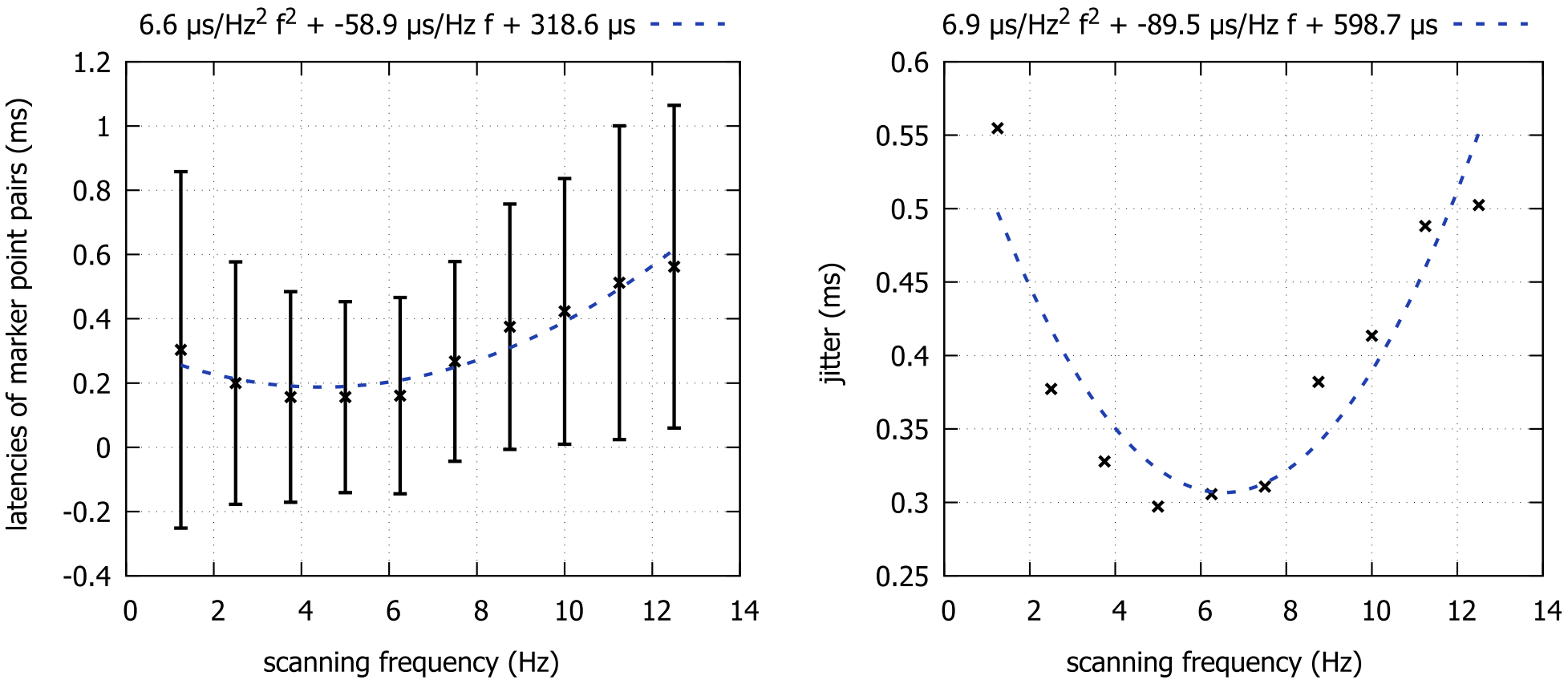

                \centering
                \includegraphics[page=3, width=0.49\linewidth]{latency_jitter_model_translated.pdf}
                \includegraphics[page=4, width=0.49\linewidth]{latency_jitter_model_translated.pdf}
                \caption{Results of the temporal calibration. \textbf{Left}: mean and standard deviation of per-marker relative latencies $\Delta t$ per scanning frequency with model of mean relative latency. \textbf{Right}: Only standard deviation of per-marker relative latencies per scanning frequency with model.}
                \label{figure-temporal-calibration-relative-latencies-summary}
            \end{figure}

            As temporal correspondence relies on a known accuracy of time measurements between both event cameras, this accuracy is calibrated. Fig.~\ref{figure-temporal-calibration-principle} depicts for a single marker measurement, expressed as corresponding 2D coordinates in both image planes, how the temporal deviation in time is measured. The first column in Fig.~\ref{figure-temporal-calibration-principle} represents a measurement of a blinking checkerboard pattern. The third column is the result of the calibration target in the exact same pose, but measured with swiping contrast edges. Distributing the corners of the checkerboard pattern across the measurement volume through multiple poses of the calibration target allows to characterise overall relative latency (mean of $\Delta t$s) and relative jitter (standard deviation of $\Delta t$s) between the two event cameras. This is repeated for a series of scanning frequencies, allowing a calibration model that predicts relative latency and relative jitter for a given scanning frequency as shown in Fig.~\ref{figure-temporal-calibration-relative-latencies-summary}.
            
\begin{figure}[h!]
                \centering
                \includegraphics[width=\linewidth]{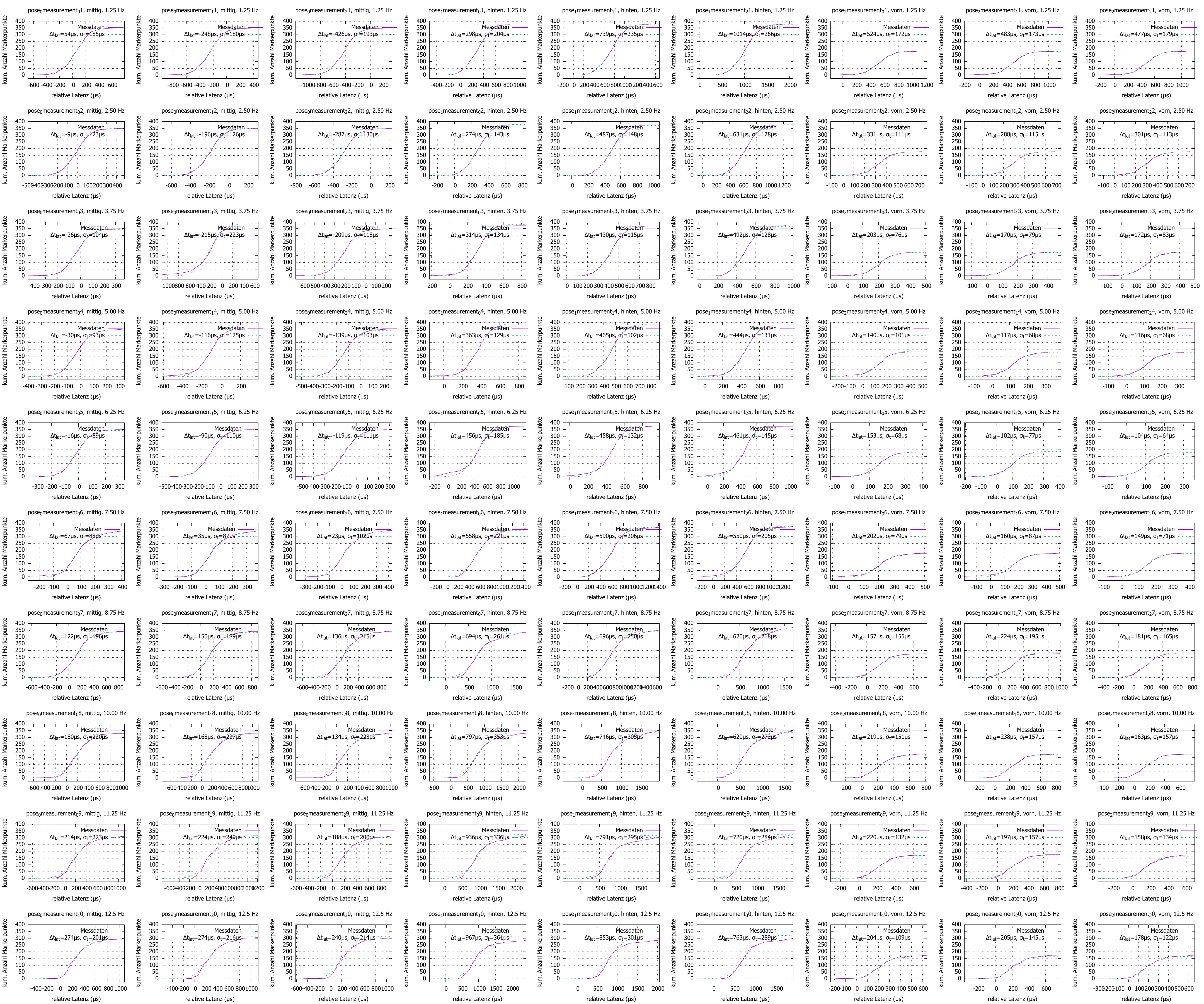}
                \caption{Distributions of per-marker latencies for various scanning frequencies (\textbf{rows}). The \textbf{first three columns} are repeated measurements at the measurement volume's central depth, \textbf{columns four to six} for repeated measurements at the back and \textbf{columns seven to nine} at the front depth of the measurement volume. The \textbf{horizontal axis} of each diagram shows a marker's relative latency $\Delta t$ of when it was measured in the primary versus the secondary event camera. The \textbf{vertical axis} is the cumulative count of marker points which varies by depth because only markers which have been in the common field of view of both event cameras can be considered as correspondences between cameras are needed.}
                \label{figure-temporal-calibration-individual-measurements-CDFs}
            \end{figure}

            For marker point, stimulus data from pixel environments of 9 by 9 pixels around the identified corner coordinates were used.
            Fig.~\ref{figure-temporal-calibration-individual-measurements-CDFs} shows individual measurements as repeated nine times for the same scanning frequency and at three different depths in the measurement volume.
            Each point in the diagram of Fig. \ref{figure-temporal-calibration-relative-latencies-summary} is summarized from all marker measurements of a row of diagrams in Fig. \ref{figure-temporal-calibration-individual-measurements-CDFs}.

        \subsection{Scan separation}
        \label{section-scan-separation}

            4D points are separated into scan intervals by clustering stimuli on a plane region of the clock target, spanning from the left to the right of the field of view of one event camera.
            Distances between stimuli are small within scans and large between scans, which is separated well with Otsu's method~\cite{Otsu79}.
            Clusters of stimuli on the clock target plane below the Otsu threshold make up a scan.
            A plane model
            \begin{equation}
            t(r,c) = t_0 - \frac r{v_r} - \frac c{v_c}
            \end{equation}
            is fitted to the stimuli $(r_i,c_i,t_i)$ of the same scan with row $r$, column $c$ and time $t$.
            The velocities $v_r$ and $v_c$ capture the motion of the image of the sampling contrast edge throughout a scan and are used to create useful bounds for the velocity in stereo matching (see Sec. \ref{section-matching-algorithm}).
            The predicted time at the central column becomes a scan's central time.
            Scan separating times are assumed to be the midpoints between two central times of adjacent scans.

        \subsection{Matching algorithm}
        \label{section-matching-algorithm}

            \newcommand{\AlgorithmComment}[1]{
                \textcolor{gray}{#1}
            }
            \newcommand{\AlgorithmSection}[1]{\textbf{#1}:}
            \newenvironment{shiftleft}{
              \list{-}{
                \setlength{\leftmargin}{2em}
                \setlength{\rightmargin}{0pt}
              }
              \relax
            }{
              \endlist
            }

            \vspace{0.25cm}
            \AlgorithmSection{Input}
            \begin{enumerate}

                \item \AlgorithmComment{primary pixel domain}

                $D_\mathrm p =  \left\{0,1,\dots,R_\mathrm p-1\right\} \times \left\{0,1,\dots,C_\mathrm p-1\right\} \subsetneq \mathbb N^2$

                \item \AlgorithmComment{secondary pixel domain}

                $D_\mathrm s = \left\{ 0,1,\dots,R_\mathrm s - 1 \right\} \times \left\{ 0,1,\dots,C_\mathrm s - 1 \right\} \subsetneq \mathbb N^2$

                \item \AlgorithmComment{secondary subpixel domain}

                $D_\mathrm{s,sub} = \left[0,R_\mathrm p-1\right] \times [0,C_\mathrm p-1] \subsetneq \mathbb R^2$
                
                \item \AlgorithmComment{primary pixel $\bm p_\mathrm p$ with reconstructed stimulus times $ \bm t_\mathrm p $}

                $ \bm p_\mathrm p=\left(r_\mathrm p,c_\mathrm p, \bm t_\mathrm p\right) \in D_\mathrm p \times \mathbb R^{\dim(\bm t_\mathrm p)}, \quad \bm t_\mathrm p = \left(t_{\mathrm p,0}, t_{\mathrm p,1}, \dots\right)$

                \item \AlgorithmComment{function for querying the secondary subrow on the epipolar line corresponding to the primary pixel $\bm p_\mathrm p$ and a given secondary column $c_\mathrm s$}

                $\begin{aligned}r_{\mathrm{s,epi}}: D_\mathrm p \times \left\{ 0,1,\dots,C_\mathrm s - 1 \right\} &\rightarrow \mathbb R \\ \left( r_\mathrm p, c_\mathrm p, c_\mathrm s \right) &\mapsto r_\mathrm s\end{aligned}$

                \item \AlgorithmComment{number of stimulus timestamps per secondary pixel}

                $n_{t,\mathrm s}: D_\mathrm s \rightarrow \mathbb N$

                \item \AlgorithmComment{secondary stimulus timestamp map $\bm t_\mathrm s$}

                $\begin{aligned}
                    \bm t_\mathrm s: D_\mathrm s &\rightarrow \mathbb R^{n_{t,\mathrm s}}\\
                    \left(r_\mathrm s, c_\mathrm s\right) &\mapsto \left(t_{\mathrm s,r_\mathrm sc_\mathrm s0}, \, t_{\mathrm s,r_\mathrm sc_\mathrm s1}, \, \dots, \,t_{\mathrm s,r_\mathrm sc_\mathrm sn_{t,\mathrm s(r_\mathrm s,c_\mathrm s)}}\right)
                \end{aligned}$
                
                \item \AlgorithmComment{temporal RMSE threshold obtained from temporal calibration}
                
                $\sigma_t \in \mathbb R_{\ge0}$

                \item \AlgorithmComment{bounds for stimulus velocity (same sign as the image of the moving contrast edge)}

                $\left(v_\mathrm{min}, v_\mathrm{max}\right) \in \mathbb R^2, \quad v_\mathrm{min}\,v_\mathrm{max} > 0$
            \end{enumerate}

            \AlgorithmSection{Output}

            \AlgorithmComment{set of pairs of pixels, each comprising a primary pixel and a corresponding secondary subpixel}
            
            $l_\mathrm m \in\mathcal P\!\left(D_\mathrm p \times D_\mathrm{s,sub}\right)$

            \vspace{0.25cm}
            \AlgorithmSection{Computation}

            \begin{shiftleft}

                \item \AlgorithmComment{Iterate over the primary pixel's stimuli.}

                $\forall\,i \in \left\{2,\dots,\dim(\bm t_\mathrm p)-1\right\}$
                
                \begin{shiftleft}

                    \item \AlgorithmComment{Iterate over the secondary event camera's pixel columns.}
                
                    $\forall\,c_\mathrm s \in \left\{2,\dots,C_\mathrm s-1\right\}$
    
                    \begin{shiftleft}
                        \item \AlgorithmComment{Iterate over three neighboring columns in the secondary event camera.}
                        
                        $\forall\,c\in\left\{c_\mathrm s-1,c_\mathrm s,c_\mathrm s+1\right\}$
    
                        \begin{shiftleft}
                            \item \AlgorithmComment{Require all three neighboring pixels to have reconstructed stimuli.}
                            
                            $n_{t,\mathrm s}\!\left(\left\lfloor r_\mathrm {s,epi}\!\left(r_\mathrm p, c_\mathrm p, c \right)\right\rceil, c\right) = 0 \quad \curvearrowright \quad\text{Go to the next column }c_\mathrm s\text.$

                            \item \AlgorithmComment{Otherwise, find the secondary stimulus closest to the primary stimulus.}

                            $\begin{aligned}
                            j^\star &\leftarrow \underset{j}{\mathrm{arg\,min}}\left\vert t_{\mathrm s,j}\!\left(\left\lfloor r_\mathrm {s,epi}\!\left(r_\mathrm p, c_\mathrm p, c \right)\right\rceil, c \right)-t_{\mathrm p,i}\right\vert \\
                            t_{\mathrm s,c}^\star &\leftarrow t_{\mathrm s,j^\star}\!\left(\left\lfloor r_\mathrm {s,epi}\!\left(r_\mathrm p, c_\mathrm p, c \right)\right\rceil, c \right)
                            \end{aligned}$
                            
                        \end{shiftleft}
    
                        \item \AlgorithmComment{Find optimal parameters for the model of the contrast edge's image from Eq. \ref{eq:contrast-edge-model-column-over-time} given the data points $\left(c_\mathrm s-1,t_{\mathrm s,c-1}^\star\right)$, $\left(c_\mathrm s,t_{\mathrm s,c}^\star\right)$, and $\left(c_\mathrm s+1,t_{\mathrm s,c+1}^\star\right)$}
    
                        \begin{equation}
                            v_\mathrm{im}^\star,t_{\mathrm{im},0}^\star \leftarrow \underset{v_\mathrm{im},t_{\mathrm{im},0}\in\mathbb R}{\mathrm{arg \,min}}
                            \sum_{k\in\left\{-1,0,1\right\}} \left[
                                t^\star_{\mathrm s,c_\mathrm s+k}
                                -
                                \left(
                                    \frac{c_\mathrm s+k}{v_\mathrm{im}}-t_{\mathrm{im},0}
                                \right)
                            \right]^2
                        \end{equation}

                        \item \AlgorithmComment{If the velocity is out of bounds, disregard this potential match. (This inequality only allows for velocities with the same sign as the sign of the bounds.)}

                        $\frac{v_\mathrm{min}}{v_\mathrm{max}} \leq \frac{v_\mathrm{im}^\star}{v_\mathrm{max}} \le 1 \quad \curvearrowright \quad \text{Go to the next column } c_\mathrm s + 1\text.$
    
                        \item \AlgorithmComment{Choose the subpixel column that corresponds to the primary stimulus' time.}
    
                        $c_\mathrm s^\star\leftarrow v_\mathrm{im}^\star\left(t_{\mathrm p,i}-t_{\mathrm{im},0}^\star\right)$
    
                        \item \AlgorithmComment{Discard columns outside of a half-pixel radius of the current three-pixel neighborhood's central pixel.}
    
                        $c_\mathrm s^\star<c_\mathrm s-\frac12\lor c_\mathrm s+\frac12\le c_\mathrm s^\star\quad \curvearrowright\quad \text{Go to the next column } c_\mathrm s + 1\text.$
    
                        \item \AlgorithmComment{Compute the deviation of secondary stimulus times to predicted times according to Eq. \ref{eq:contrast-edge-model-column-over-time}.}
    
                        \begin{equation}
                            \Delta t_\mathrm{im}\leftarrow\sqrt{
                                \frac13\sum_{k\in\left\{-1,0,1\right\}} \left[
                                t^\star_{\mathrm s,c_\mathrm s+k}
                                -
                                \left(
                                    \frac{c_\mathrm s+k}{v_\mathrm{im}}-t_{\mathrm{im},0}
                                \right)
                            \right]^2
                            }
                        \end{equation}
    
                        \item \AlgorithmComment{Discard this triple of stimuli if its deviation is too large.}
    
                        $\Delta t_\mathrm{im} > \sigma_t \quad \curvearrowright \quad \text{Go to the next column } c_\mathrm s + 1\text.$
    
                        \item \AlgorithmComment{Find the line which runs optimally through the triple of pixels with the equation} 
                        
                        \begin{equation*}
                            r_{\mathrm{s,approx}}(c)=a\,c+b
                        \end{equation*}
                        
                        \AlgorithmComment{given by the data points $\left(r_\mathrm{s,epi}\left(r_\mathrm p,c_\mathrm p,c_\mathrm s-1\right),c_\mathrm s-1\right)$, $\left(r_\mathrm{s,epi}\left(r_\mathrm p,c_\mathrm p,c_\mathrm s\right),c_\mathrm s\right)$, and $\left(r_\mathrm{s,epi}\left(r_\mathrm p,c_\mathrm p,c_\mathrm s+1\right),c_\mathrm s+1\right)$}
    
                        \begin{equation}
                            a^\star,b^\star
                            \leftarrow
                            \underset{a,b\in\mathbb R}{\mathrm{arg\,min}}
                            \sum_{k\in\left\{-1,0,1\right\}}
                            \left[
                                r_\mathrm{s,epi}\!\left(
                                    r_\mathrm p,c_\mathrm p,c_\mathrm s+k
                                \right) -
                                    a(c_\mathrm s+k) - b
                            \right]^2
                        \end{equation}
    
                        \item \AlgorithmComment{Extend the list of corresponding subpixels by the found pair.}
    
                        $l_\mathrm m\leftarrow l_\mathrm m\cup\left\{
                            \left(
                                \left(r_\mathrm p, c_\mathrm p\right),
                                \left(r_{\mathrm{s,approx}}\left(c_\mathrm s^\star\right),c_\mathrm s^\star\right)
                            \right)
                        \right\}$
                    
                    \end{shiftleft}
                    
                \end{shiftleft}
                
            \end{shiftleft}

        \subsection{Motion compensation workflow}

        \subsection{Reconstructed dragons}
            \begin{figure}[h!]
                \includegraphics[width=\linewidth]{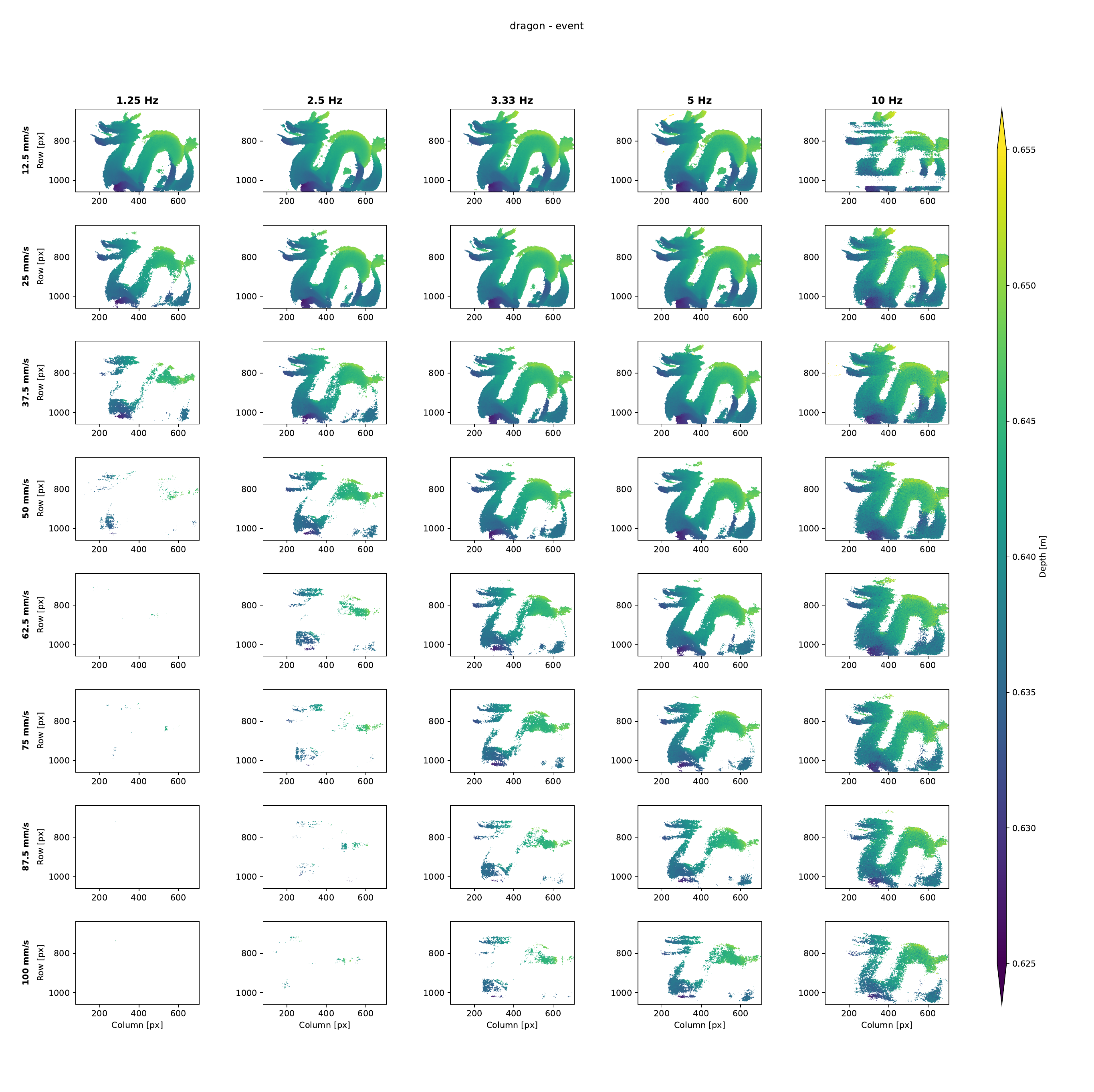}
                \caption{Event-based motion-compensated dynamic point clouds at different scanning frequencies (\textbf{columns}) and object velocities (\textbf{rows}).}
            \end{figure}

            \begin{figure}[h!]
                \includegraphics[width=\linewidth]{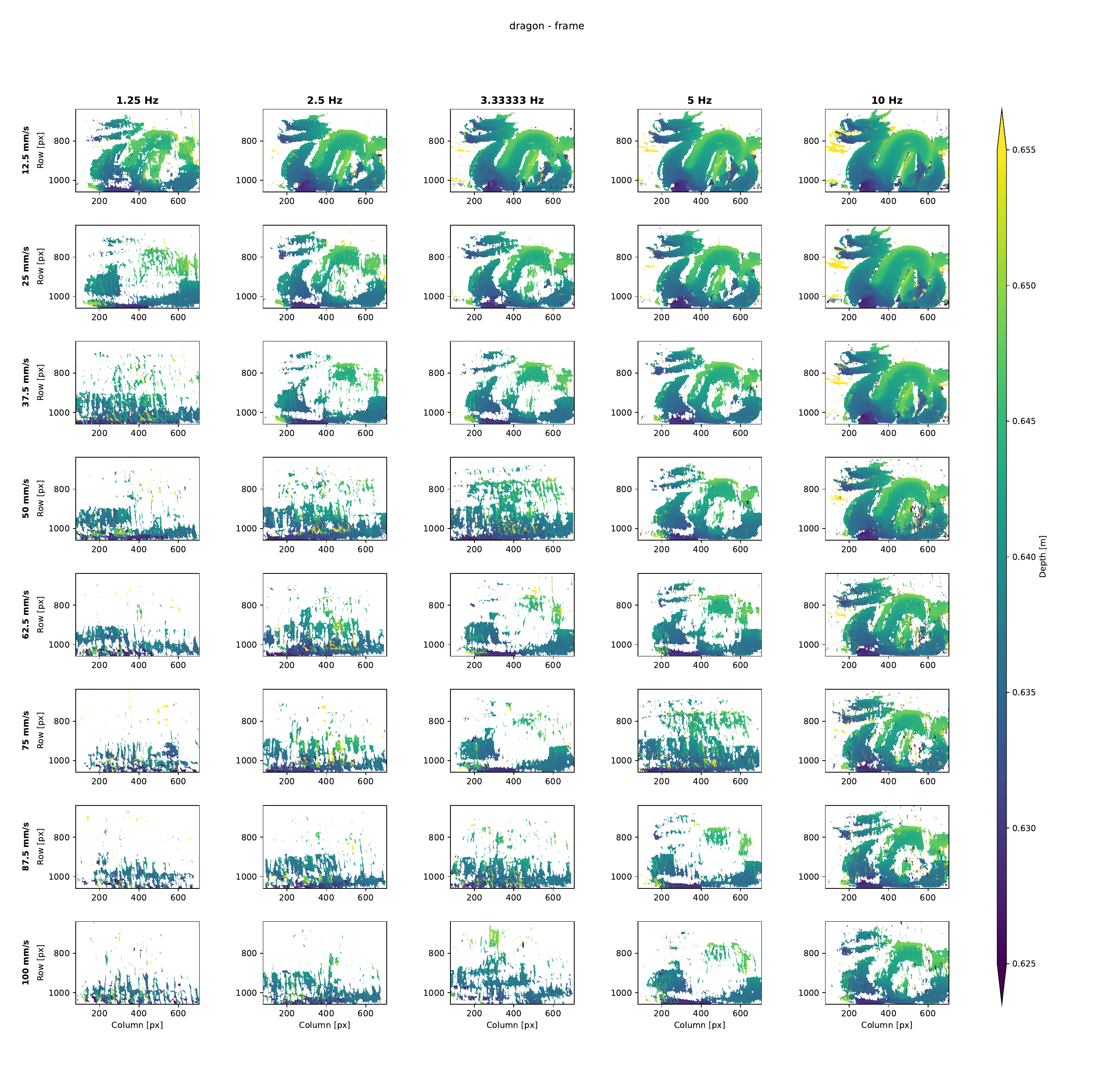}
                \caption{Frame-based motion-compensated dynamic point clouds at different scanning frequencies (\textbf{columns}) and object velocities (\textbf{rows}).}
            \end{figure}

        \subsection{Details from the reconstruction pipeline}
        \label{supplement-section-details-from-the-reconstruction-pipeline}

\begin{figure}
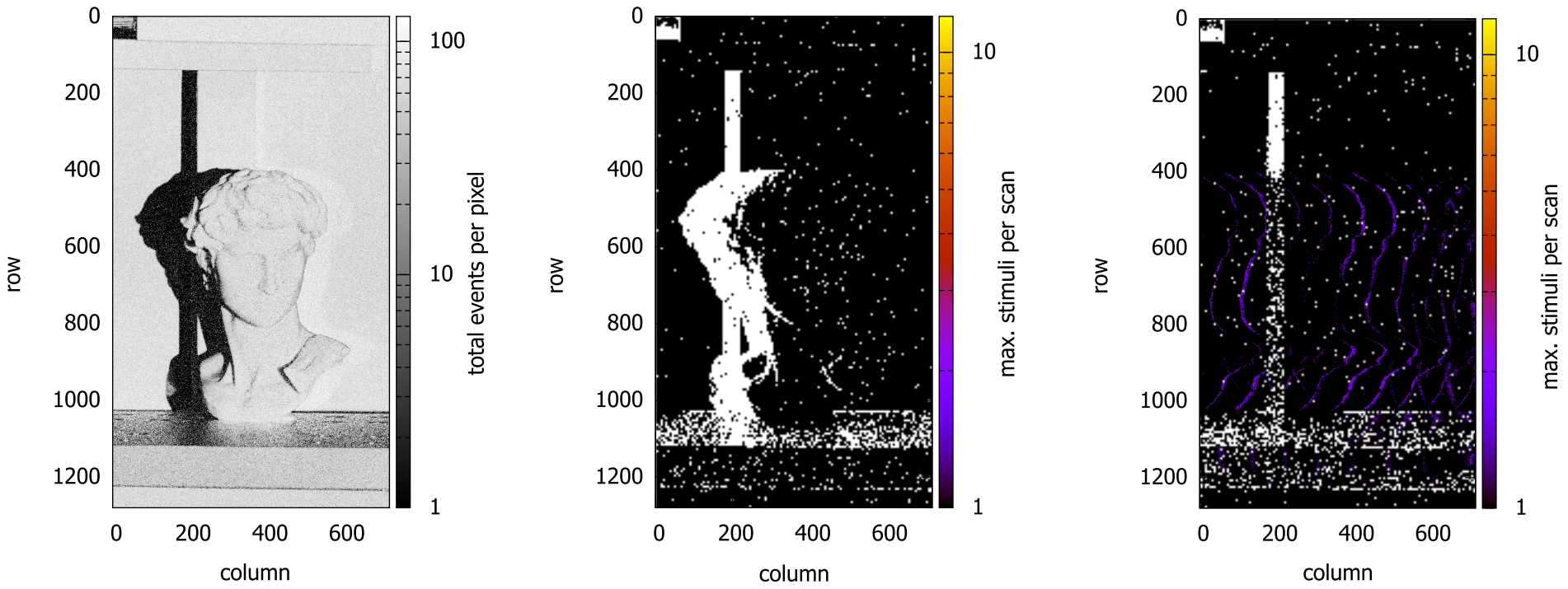

                \centering
                \includegraphics[width=0.32\linewidth, page=6]{max_stimuli_per_scan_translated.pdf}
                \includegraphics[width=0.32\linewidth, page=4]{max_stimuli_per_scan_translated.pdf}
                \includegraphics[width=0.32\linewidth, page=5]{max_stimuli_per_scan_translated.pdf}
                \caption{
                    \textbf{Left}: The David figure as observed by the primary event camera in terms of event counts per pixel.
                    \textbf{Center and right}: Maximum number of stimuli per pixel per scan (maximum over all scans) in a static (\textbf{center}) and dynamic (\textbf{right}) measurement.
                    In the static case, most pixels have only seen a single contrast stimulus, most likely that of the passing contrast edge. Conversely, in the dynamic case, the moving object's border, creating sufficient contrast with the background, seems to have induced additional contrast stimuli.
                }
                \label{fig:stimulus-ambiguity}
            \end{figure}

            Ambiguity can be visualised when counting stimuli per pixel per scan.
            If a pixel has seen two stimuli during a single scan, if scan separation worked properly, only one of them may have been triggered by the moving contrast edge's image.
            Other stimuli must come from different sources, e.g. from contrast features of the moving object, which is visualized in Fig.~\ref{fig:stimulus-ambiguity}.

\begin{figure}
                \centering
                \includegraphics[width=0.49\linewidth, page=1]{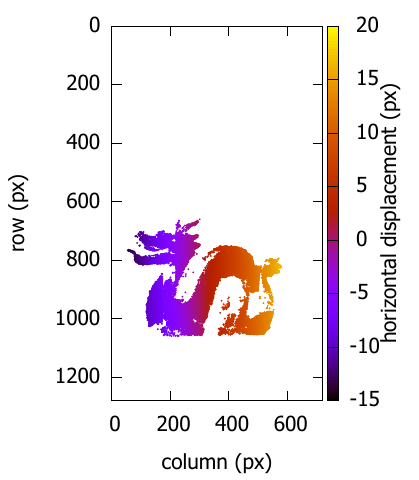}
                \includegraphics[width=0.49\linewidth, page=2]{displacements.pdf}
                \includegraphics[width=0.49\linewidth, page=3]{displacements.pdf}
                \includegraphics[width=0.49\linewidth, page=4]{displacements.pdf}
                \caption{
                    Visualization of subscan motion with 4D points from a single scan.
                    Color shows horizontal displacements (before vs. after motion compensation) per 4D point.
                }
                \label{fig:subscan-motion}
            \end{figure}

            Significant subscan motion is made visible in Fig.~\ref{fig:subscan-motion}.
            The point cloud becomes compressed along the scanning direction when compensated because the contrast edge scanned against the direction of motion.
            If the contrast edge would have scanned with the direction of motion, the compensated point cloud would have been elongated along the horizontal axis.
            Because this object does not extend along the full horizontal length of the image plane, it does not show the over $70\,\mathrm{px/scan}$ as derived earlier.

\end{document}